\documentclass{gji}

\let\bibhang\relax
\usepackage[authoryear]{natbib}
\bibpunct{(}{)}{;}{a}{}{,}

\providecommand{\newblock}{\hskip .11em plus .33em minus .07em}

\usepackage{amsmath,amssymb}
\usepackage{timet}
\usepackage[colorlinks=true,urlcolor=blue,citecolor=black,linkcolor=black]{hyperref}
\usepackage{graphicx}
\providecommand{\figcolwidth}{\columnwidth}

\title[Fast evaluation of spherical harmonic models]{Fast evaluation of spherical harmonic models at scattered points in a spherical shell}
  
\author[P. Alken, J. K. Burchill]
  {Patrick Alken$^1$ \\
  $^1$ Cooperative Institute for Research in Environmental Sciences, University of Colorado, Boulder, CO, USA \\
  \and
  Johnathan K. Burchill$^2$ \\
  $^2$ Department of Physics and Astronomy, University of Calgary, Calgary, AB, Canada
  }

\begin{document}

\maketitle

\begin{summary}
Global models of the geomagnetic and gravity fields are spherical harmonic expansions, and evaluating a
model of degree $L$ by direct summation costs $O(L^2)$ operations at each point. The processing
of satellite data needs these models at many millions of scattered points. We present a
method that evaluates internal potential-field models and their first and second derivatives at
arbitrary points in a spherical shell, at a cost per point that does not depend on $L$. A set-up done once
for a given model, shell and accuracy is followed by an evaluation at every point. The radial factors are approximated on the shell by a small set of functions from a weighted
singular value decomposition. The weights come from the per-degree mean squares of the irreducible
components of the field (radial, horizontal and shear), so that one radial basis serves all of them. The
number of functions is the smallest for which a bound on the largest radial error of each component,
relative to its own size, is within half a given relative tolerance. Each resulting angular function is represented
exactly as a two-dimensional Fourier series on a torus that covers the sphere twice, and is sampled once,
by fast Fourier transforms, on a grid pre-sharpened as in a non-uniform fast Fourier transform. A point
then costs a single weighted sum over a small block of nearby grid nodes, which is shared by
all requested components and radial functions, and needs no special treatment at the poles. The width of the block is set mainly by the requested accuracy,
not by the model degree. The set-up costs $O(L^3)$
operations, and the memory of the grid grows as $L^2$ for each requested component.
We tested the method with the lithospheric field model LCS-1 (degree 185) at 13 years of
positions of the three Swarm satellites, and with the Earth Gravitational Model 2008 (degree 2190) at
4 years of positions of the Gravity field and steady-state Ocean Circulation Explorer (GOCE)
satellite, against
direct summation on every position, and the gravity model also on Earth's topographic surface. The
maximum error of every component stayed below the tolerance, for tolerances from $10^{-3}$ to $10^{-13}$
for the magnetic model and at $10^{-6}$ and $10^{-10}$ for both models. In double-precision arithmetic,
the tolerance can be set as low as $10^{-12}$ at all altitudes, including Earth's topographic surface, and as low as $10^{-13}$ on satellite
shells. With both methods run on the same
processors, and including the set-up, the method was up to 74 times faster than direct
summation for the magnetic model and up to 3200 times faster for the gravity model at the satellite positions, the
gain growing with the model degree.
For both models the set-up is repaid after a few tens of thousands of points. The method is implemented
in the open-source library potsynth.
\end{summary}


\section{Introduction}

Global models of Earth's magnetic and gravity fields are represented by a scalar potential expanded in spherical harmonics (SH). In geomagnetism the large-scale time-varying internal field is described by such a scalar potential parametrized by Gauss coefficients \citep{Gauss1839,Langel1987}, e.g. the International Geomagnetic Reference Field (IGRF), which extends to SH degree and order 13 \citep{Beggan2026}. Additionally, the time-invariant internal field modeling lithospheric anomalies is described by models such as LCS-1 \citep{Olsen2017}, which extends to SH degree and order 185. In geodesy the corresponding Stokes coefficients define models such as EGM2008, complete to degree and order 2159 with additional coefficients to degree 2190 \citep{Pavlis2012}, and satellite gravity gradiometry provides measurements of second derivatives of the gravitational potential, represented by the gravity gradient tensor \citep{Rummel2011}.

Such models are needed at the positions of satellite or ground measurements, and mostly as first and second derivatives of the potential (the magnetic field and its gradient, or the gravitational acceleration and the gravity gradient tensor). These positions are numerous: each of the three satellites of the Swarm magnetic mission \citep{FriisChristensen2006} records about $3\times10^{7}$ vector measurements per year at 1~Hz. Model building, data selection, residual analysis and the removal of one field source before another is studied all require model evaluations at many observation points. Direct evaluation of an expansion to maximum degree $L$ is expensive, costing $O(L^2)$ operations per point, one for each coefficient: 195 for the IGRF, $34\,595$ for LCS-1 and about $4.8\times10^{6}$ for EGM2008. At high degree the Legendre recursions also need care to avoid underflow and keep their accuracy \citep{HolmesFeatherstone2002,Fukushima2012}.

Fast spherical harmonic transforms reduce this cost dramatically when the points form a regular grid on a sphere \citep{Schaeffer2013,ReineckeSeljebotn2013,WieczorekMeschede2018}. Observations, however, are often not on a grid and not on a sphere: satellite measurements are scattered through a shell whose thickness depends on orbital parameters, and surface data follow the topography. The problem is therefore to evaluate a model and its derivatives at many points scattered in both angle and radius. Two lines of work each address one part of it (Section~\ref{sec:background}): the gradient approach of physical geodesy handles the radius, continuing gridded values to each point with a Taylor series in height \citep{Moritz1980,Hirt2012}, and methods based on the double Fourier sphere and the non-uniform fast Fourier transform (NUFFT) handle the angles, evaluating expansions at arbitrary points on a sphere \citep{KunisPotts2003,Reinecke2023,Belkner2024}.

In the NUFFT-based methods the radius is either absent, because all points lie on one sphere, or handled, as in the gradient approach, by a local expansion about a reference surface. Because the radial terms of the expansion decay with height at a rate that increases with spherical harmonic degree, such an expansion needs many terms for a shell that spans several hundred kilometers or that starts at the Earth's surface (Section~\ref{sec:taylor}). The needlet method of \citet{Ivanov2018} instead interpolates between precomputed grids on several dozen surfaces (Section~\ref{sec:bg-3d}). Moreover, the radial, horizontal and (for tensors) shear components of an internal field can differ greatly in size (Section~\ref{sec:requirement}). A useful accuracy requirement should therefore hold for each component relative to its own size.

In this paper we describe a method that evaluates an internal potential-field model and its first and second derivatives at arbitrary points in a spherical shell $r_{\min}\le r\le r_{\max}$, at a cost per point that does not depend on $L$ (Section~\ref{sec:overview}). The method rests on three ideas.
\begin{enumerate}
\item \emph{A model-adapted radial basis.} The radial factors of the expansion, one for each degree and each derivative order requested, are approximated on the shell by a small set of functions from a weighted singular value decomposition, a model-adapted alternative to a Taylor series in height or to interpolation between several dozen
precomputed surfaces (Section~\ref{sec:radial}). For LCS-1 ($L=185$) on a 250--800~km altitude shell, 10--14 radial functions replace the 185 radial powers for requested relative accuracies from $10^{-6}$ to $10^{-10}$.

\item \emph{Error control.} The weights come from the per-degree mean squares of the irreducible components of the field (radial, horizontal and shear), so that a single radial basis bounds the mean-square error of each irreducible component relative to its own size, in any orientation of the coordinate system. The number of functions is the smallest for which a bound on the largest radial error of each irreducible component, from the addition theorem for spin-weighted spherical harmonics, is within half the tolerance at every radius of the shell (Section~\ref{sec:svd}). The window width is checked against direct summation after the set-up (Section~\ref{sec:window}), and the maximum errors are verified numerically, including on Earth's topographic surface (Section~\ref{sec:accuracy}).

\item \emph{An exact angular representation with a precomputed NUFFT.} Each angular function is converted
exactly into a two-dimensional Fourier series on the torus of the double Fourier sphere, with the sign
$(-1)^s$ for a component with $s$ horizontal indices ($s=1$ for the horizontal components of a vector,
$s=2$ for the horizontal shear of a tensor)
(Section~\ref{sec:bg-nufft}); we extend this to the five
colatitude operators of the field and its derivatives. Where \citet{Ivanov2018} evaluate the series with
needlets over 26 to 32 grid nodes in each direction, we divide its coefficients by the transform of a narrow
window and compute the grid by one fast Fourier transform (FFT) at set-up, as in a NUFFT. A point then costs
a single weighted sum over $w\times w$ grid nodes, with $w=7$ at a tolerance $\varepsilon=10^{-6}$ and 11 at
$10^{-10}$ on satellite shells, shared by all outputs and radial functions (Sections~\ref{sec:fourier}
and~\ref{sec:grid}).
\end{enumerate}

We test the method, as implemented in the open-source library potsynth (Data availability), in three
settings (Section~\ref{sec:accuracy}): LCS-1 at $1.22\times10^9$ positions of the
Swarm satellites, EGM2008 at $1.05\times10^8$ positions of the Gravity field and steady-state Ocean
Circulation Explorer \citep[GOCE;][]{Rummel2011}, and EGM2008 on Earth's topographic surface. In all three,
every irreducible component meets the tolerance, at $10^{-6}$ and $10^{-10}$, and for LCS-1 at every
tolerance from $10^{-3}$ to $10^{-13}$; on the topographic surface EGM2008 also meets $10^{-12}$. In
double-precision arithmetic the tolerance can therefore be set as low as $10^{-12}$ at all altitudes, and as low as $10^{-13}$ on satellite
shells. Including the set-up, the method is up to
74 times faster than direct summation for LCS-1 and up to 3200 times
faster for EGM2008 at the GOCE positions, and 3200 times faster on a 1 arc-minute grid on Earth's
surface (Section~\ref{sec:performance}). Finally, we compare potsynth with the published software of
\citet{IvanovPetrushev2020}, the closest method for points scattered in a shell, on the model their software was written for, the
Enhanced Magnetic Model EMM2017 \citep[$L=790$;][]{EMM2017}, in the Swarm shell, where both reach the same accuracy at
$\varepsilon=10^{-6}$ and potsynth is 320 times faster to set up and 51 times faster per point on one thread
(Section~\ref{sec:performance}).

The paper is organized as follows. Section~\ref{sec:background} reviews fast spherical harmonic transforms, the gradient approach, NUFFT-based methods and a needlet method for scattered points in three dimensions. Section~\ref{sec:problem} states the problem and sets out the models and their normalization, the
magnetic and gravity outputs, their irreducible components (radial, horizontal and shear), and the accuracy
requirement, and Section~\ref{sec:overview} gives an overview of the method. Section~\ref{sec:radial}
derives the radial separation, its weights and the resulting error bound, and compares it with a Taylor
series in height. Section~\ref{sec:fourier} gives the exact Fourier representation on the torus,
and Section~\ref{sec:grid} the pre-sharpened grid, its compact storage and the evaluation at a point.
Sections~\ref{sec:accuracy} and~\ref{sec:performance} report the measured accuracy and computational
cost for magnetic and gravity models, and compare the method with direct summation and with the software of
\citet{IvanovPetrushev2020}.
Section~\ref{sec:conclusions} summarizes our conclusions and the limits of the method, Appendix~\ref{app:notation} lists the notation,
Appendix~\ref{app:norms} derives the mean squares of the irreducible components, Appendix~\ref{app:radial} gives the details of computing the radial basis, and Appendix~\ref{app:vshfield} extends the method to vector fields that are not gradients of a potential.

\section{Background}
\label{sec:background}

\subsection{Grids and the gradient approach}
\label{sec:bg-grid}

On a regular grid on a sphere, a spherical harmonic expansion separates into a Fourier series in longitude, evaluated with an FFT, and a Legendre transform in colatitude, which can itself be accelerated \citep{Colombo1981,DriscollHealy1994,Mohlenkamp1999,Healy2003,RokhlinTygert2006}. These fast spherical harmonic transforms are mature and widely used \citep{Schaeffer2013,ReineckeSeljebotn2013,WieczorekMeschede2018}, and two-dimensional Fourier methods have a long history in geodesy as well \citep{SneeuwBun1996}. In geodesy the height dependence is commonly handled by synthesizing the field and its radial derivatives on a reference surface and continuing them to each point with a Taylor series in height, the gradient approach \citep{Moritz1980,Hirt2012}. Its accuracy depends on the distance from the reference surface and on the degree, and every additional term requires another synthesis.

\subsection{Arbitrary points: the double Fourier sphere and the NUFFT}
\label{sec:bg-nufft}

Fast methods also exist for points scattered on the sphere rather than on a grid. The expansion is rewritten as a two-dimensional Fourier series in which the colatitude is extended to a full period, so that $(\theta,\phi)$ become coordinates on a torus that covers the sphere twice: this is the double Fourier sphere method of \citet{Merilees1973} and \citet{Orszag1974}, studied further by \citet{Townsend2016}, with fast and stable conversions between the two sets of coefficients given by \citet{Slevinsky2019}. The Fourier series is then evaluated at the scattered points with a NUFFT \citep{DuttRokhlin1993,Potts2001,GreengardLee2004,Barnett2019}. This combination is the fast spherical Fourier transform at arbitrary nodes of \citet{KunisPotts2003}, available in the NFFT library \citep{Keiner2009}.

In geodesy, \citet{Moazezi2016} used a non-equispaced FFT to synthesize gravity-field functionals and their derivatives at arbitrary points, and treated the topographic heights with Taylor and Pad\'e expansions about a reference surface. The combination of the double Fourier sphere and a NUFFT has also been applied in cosmology, where the gravitational lensing of the cosmic microwave background requires its spherical harmonic expansion at points displaced from a regular grid. Vector and tensor components need one more step. Each physical point appears twice on the torus, at $(\theta,\phi)$ and $(2\pi-\theta,\phi+\pi)$, and the unit vectors $\hat{\boldsymbol\theta}$ and $\hat{\boldsymbol\phi}$ point in opposite directions at the two, so the second copy of a component with $s$ horizontal indices is $(-1)^s$ times the first; with this sign the doubled function is smooth across the poles (Section~\ref{sec:trigpoly}). In cosmology, such components are combined into spin-weighted functions of spin weight $\pm s$ \citep{HuffenbergerWandelt2010,McEwenWiaux2011}. \citet{Reinecke2023} used this sign with a NUFFT to evaluate spin-weighted expansions at the displaced points of lensing, and \citet{Belkner2024} implemented the scalar case on GPUs.

\subsection{Scattered points in three dimensions}
\label{sec:bg-3d}

\citet{Ivanov2018} developed a method for evaluating gravimetric quantities of EGM2008 at points scattered
in three dimensions. They convert the model to solid ellipsoidal harmonics and precompute each quantity on
regular grids on 38 to 55 confocal ellipsoids, from 125~m below the reference ellipsoid to 544~km above it.
On each ellipsoid the quantity is a bivariate trigonometric polynomial in ellipsoidal coordinates, as in the
double Fourier sphere, and is evaluated with tensor-product trigonometric needlets over 26 to 32 grid nodes
in each direction; Lagrange interpolation across the 6 to 10 nearest ellipsoids then gives the value at the
point. The grids are computed once for each quantity, from the disturbing potential to its second radial
derivative, and each quantity is then evaluated separately, with a target relative error of $10^{-6}$. \citet{IvanovPetrushev2020}
applied the method to the geomagnetic field. Their shell begins below the reference ellipsoid, so it includes points on the geoid that lie inside the reference sphere; the method described here evaluates both kinds of model at such points too (Section~\ref{sec:potential}).

\section{Formulation}
\label{sec:problem}

The task is to evaluate an internal potential-field model of maximum degree $L$, and its first and
second derivatives, at $N$ points $(r_j,\theta_j,\phi_j)$, $j=1,\ldots,N$, in a spherical shell
$r_{\min}\le r_j\le r_{\max}$. The angles are arbitrary and include the poles, and each irreducible
component of the output (radial, horizontal or shear) is to be accurate to a tolerance $\varepsilon$ relative to its
own size. Here we define the model, the outputs, their irreducible components and the accuracy requirement
(Sections~\ref{sec:potential}--\ref{sec:requirement}); Table~\ref{tab:notation} (Appendix~\ref{app:notation}) summarizes the notation.

\begin{table*}
\caption{Irreducible components and their functionals (eq.~\ref{eq:channel}) for the gravity potential $V$, the
acceleration $\mathbf g=\nabla V$ and the gradient tensor $\boldsymbol\Gamma=\nabla\nabla V$. The functionals of an
irreducible component share its radial power $p$ and degree factor $\alpha_l$; $s$ is the number of horizontal
indices (Section~\ref{sec:vsh}). The magnetic field and its gradient are $\mathbf B=-\mathbf g$ and
$\nabla\mathbf B=-\boldsymbol\Gamma$ with $K=a$.}
\label{tab:channels}
\begin{tabular}{@{}lrrllll}
\hline
Irreducible component & $p$ & $s$ & $\alpha_l$ & Functional & $\Theta_c$ & $D_c$\\
\hline
potential & 1 & 0 & $K$ & $V$ & $\bar P_l^m$ & 1\\[4pt]
radial & 2 & 0 & $-(K/a)(l+1)$ & $g_r$ & $\bar P_l^m$ & 1\\[4pt]
horizontal & 2 & 1 & $K/a$ & $g_\theta$ & ${\rm d}\bar P_l^m/{\rm d}\theta$ & 1\\
 & & & & $g_\phi$ & $\bar P_l^m/\sin\theta$ & $\partial_\phi$\\[4pt]
radial--radial & 3 & 0 & $(K/a^2)(l+1)(l+2)$ & $\Gamma_{rr}$ & $\bar P_l^m$ & 1\\[4pt]
radial--horizontal & 3 & 1 & $-(K/a^2)(l+2)$ & $\Gamma_{r\theta}$ & ${\rm d}\bar P_l^m/{\rm d}\theta$ & 1\\
 & & & & $\Gamma_{r\phi}$ & $\bar P_l^m/\sin\theta$ & $\partial_\phi$\\[4pt]
horizontal shear & 3 & 2 & $K/a^2$ & $\Gamma_{\theta\theta}-\Gamma_{\phi\phi}$ & $\mathcal A_l^m$ & 1\\
 & & & & $\Gamma_{\theta\phi}$ & $\mathcal B_l^m$ & $\partial_\phi$\\
\hline
\end{tabular}
\end{table*}

\subsection{Internal potential fields}
\label{sec:potential}

Outside its sources, a magnetic or gravity field derives from a scalar potential $V$ that satisfies
Laplace's equation, $\nabla^2V=0$. We use geocentric spherical coordinates $(r,\theta,\phi)$ (radius,
colatitude and longitude), a reference radius $a$, and the dimensionless inverse radius
\begin{equation}
  u=\frac{a}{r}.
  \label{eq:u}
\end{equation}
A field whose sources lie inside the sphere $r=a$ (an internal field) has the potential
\begin{multline}
  V(r,\theta,\phi)=K\sum_{l=l_{\min}}^{L}\sum_{m=0}^{\min(l,M)}u^{l+1}\,\bar P_l^m(\cos\theta)\\
  \times\left[C_l^m\cos m\phi+S_l^m\sin m\phi\right],
  \label{eq:V}
\end{multline}
where $l$ is the degree, $m$ the order, $L$ the maximum degree and $M\le L$ the maximum order (for
EGM2008, $L=2190$ and $M=2159$). $C_l^m$ and $S_l^m$ are the model coefficients and $K$ is a
constant: $K=a$ for the magnetic potential and $K=GM/a$ for gravity, where $GM$ is the geocentric
gravitational constant. The sum starts at $l_{\min}=1$ for the geomagnetic field, which has no monopole term because
$\nabla\cdot\mathbf B=0$, and at $l_{\min}=0$ for gravity, whose degree-0 term is the point-mass potential $GM/r$.

The $\bar P_l^m$ are the associated Legendre functions, $4\pi$-normalized (fully normalized) and
without the Condon--Shortley phase, so that the real spherical harmonics
\begin{equation}
  \bar Y_l^{m,\cos}=\bar P_l^m(\cos\theta)\cos m\phi,\quad
  \bar Y_l^{m,\sin}=\bar P_l^m(\cos\theta)\sin m\phi
  \label{eq:Ybar}
\end{equation}
are orthonormal under the average over the unit sphere,
\begin{equation}
  \langle f\rangle=\frac{1}{4\pi}\int_{S^2}f\,{\rm d}\Omega,\qquad
  \bigl\langle\bar Y_l^{m,\chi} \bar Y_{l'}^{m',\chi'}\bigr\rangle
  =\delta_{ll'}\delta_{mm'}\delta_{\chi\chi'},
  \label{eq:orth}
\end{equation}
where $\chi$ and $\chi'$ each stand for $\cos$ or $\sin$. Where the distinction between cosine and sine terms does not matter, we
write $\bar Y_l^m$ for either harmonic. The
squared amplitude of degree $l$ is
\begin{equation}
  \|C_l\|^2=\sum_{m=0}^{\min(l,M)}\left({C_l^m}^2+{S_l^m}^2\right).
  \label{eq:Cl}
\end{equation}
Geomagnetic models are usually given as Schmidt semi-normalized Gauss coefficients $g_l^m,h_l^m$. Since
the Schmidt functions are $P_l^m=\bar P_l^m/\sqrt{2l+1}$, the conversion is
\begin{equation}
  C_l^m=\frac{g_l^m}{\sqrt{2l+1}},\qquad S_l^m=\frac{h_l^m}{\sqrt{2l+1}}.
  \label{eq:schmidt}
\end{equation}
Gravity models such as EGM2008 are distributed as fully normalized Stokes coefficients and need no
conversion.

The expansion represents the field outside its sources. In practice, both kinds of model are also
evaluated on Earth's surface, which lies inside $r=a$ over much of the globe, since the radius of the
reference ellipsoid falls from 6378.1~km at the equator to 6356.8~km at the poles, so that $u>1$ there.
The method evaluates the truncated sum at any $u$, since it is a finite sum, and keeps the tolerance
for $u>1$ (Sections~\ref{sec:svd}, \ref{sec:window} and \ref{sec:accuracy}). Whether the sum represents the field there, inside the sphere
which encloses the sources, is a property of the model and not of the method. In terms of $u$, the shell is the interval $u_{\min}\le u\le u_{\max}$ with
$u_{\min}=a/r_{\max}$ and $u_{\max}=a/r_{\min}$. For
a satellite shell from 250 to 800~km altitude and $a=6371.2$~km, the reference radius of LCS-1, this
interval is $[0.888,\,0.962]$; EGM2008 uses $a=6378.1363$~km.

\subsection{Outputs and functionals}
\label{sec:channels}

The outputs are the magnetic field $\mathbf B=-\nabla V$ and its gradient tensor $\nabla\mathbf B$,
and, for gravity, the potential $V$, the gravitational acceleration $\mathbf g=\nabla V$ and the
gravity gradient tensor (the Marussi tensor of geodesy) $\boldsymbol\Gamma=\nabla\nabla V$. In the following we write the outputs for gravity; the
magnetic equivalents are $\mathbf B=-\mathbf g$ and $\nabla\mathbf B=-\boldsymbol\Gamma$, with $K=a$. Their components are taken in
the local orthonormal frame $(\hat{\mathbf r},\hat{\boldsymbol\theta},\hat{\boldsymbol\phi})$, with the
gradient
\begin{equation}
  \nabla=\hat{\mathbf r}\,\frac{\partial}{\partial r}+\frac{1}{r}\nabla_1,\qquad
  \nabla_1=\hat{\boldsymbol\theta}\,\frac{\partial}{\partial\theta}
  +\hat{\boldsymbol\phi}\,\frac{1}{\sin\theta}\frac{\partial}{\partial\phi},
  \label{eq:grad}
\end{equation}
where $\nabla_1$ is the gradient on the unit sphere. For the gradient tensor we use the five independent
combinations $\Gamma_{rr}$, $\Gamma_{r\theta}$, $\Gamma_{r\phi}$, $\Gamma_{\theta\theta}-\Gamma_{\phi\phi}$ and $\Gamma_{\theta\phi}$ of
\citet{RummelvanGelderen1992}, which \citet{Kotsiaros2016} adapted to $\nabla\mathbf B$. Because
$\nabla^2V=0$ makes the tensor trace-free, the diagonal horizontal components follow from them as
$\Gamma_{\theta\theta}=\frac12\bigl(-\Gamma_{rr}+(\Gamma_{\theta\theta}-\Gamma_{\phi\phi})\bigr)$ and
$\Gamma_{\phi\phi}=\frac12\bigl(-\Gamma_{rr}-(\Gamma_{\theta\theta}-\Gamma_{\phi\phi})\bigr)$. Section~\ref{sec:vsh} explains
why these combinations, rather than the individual components, are the natural ones.

Each component is again a sum over degree and order, and all of them share one form. Differentiation acts
on the three factors of a term of eq.~(\ref{eq:V}) separately. A radial derivative, or the factor $1/r$
that comes with an angular derivative, raises the power of $u$ by one and multiplies the term by a factor
that depends only on the degree; a derivative in colatitude acts on $\bar P_l^m$; and a derivative in
longitude exchanges $\cos m\phi$ and $\sin m\phi$. Every output component is therefore a sum $f_c$,
with $c$ as its label, of the form
\begin{multline}
  f_c(r,\theta,\phi)=\sum_{l=l_{\min}}^{L}\sum_{m=0}^{\min(l,M)}
  \alpha_l\,u^{l+p}\;\Theta_c\!\left[\bar P_l^m\right]\!(\theta)\\
  \times D_c\!\left[C_l^m\cos m\phi+S_l^m\sin m\phi\right],
  \label{eq:channel}
\end{multline}
with a degree factor $\alpha_l$, a radial power $p$ ($p=1$ for the potential, 2 for first and 3 for
second derivatives), an operator $\Theta_c$ in colatitude, and an operator $D_c$ in longitude that is
either the identity or $\partial/\partial\phi$. Following physical geodesy, we call such a sum a \emph{functional} of the potential
\citep[e.g.][]{Moritz1980,RummelvanGelderen1995}: it is linear in the coefficients, and the factor that
multiplies each coefficient, $\alpha_l\,u^{l+p}\,\Theta_c[\bar P_l^m]$ times $D_c$ applied to
$\cos m\phi$ or $\sin m\phi$, is the functional's response to that coefficient alone, much as a Green's
function is the response to a point source. The expressions themselves are standard for gravity
\citep[e.g.][]{PetrovskayaVershkov2006,FantinoCasotto2009} and for the magnetic field
\citep[e.g.][]{KotsiarosOlsen2012,Du2015}; we write them in the one form of eq.~(\ref{eq:channel})
for convenience. This form lets every functional share one radial separation, which depends only on $p$, and one angular
representation, which depends only on $\Theta_c$ and $D_c$. Five colatitude operators are needed:
\begin{gather}
  \bar P_l^m,\qquad
  \frac{{\rm d}\bar P_l^m}{{\rm d}\theta},\qquad
  \frac{\bar P_l^m}{\sin\theta},\nonumber\\
  \mathcal A_l^m=\frac{{\rm d}^2\bar P_l^m}{{\rm d}\theta^2}-\cot\theta\,\frac{{\rm d}\bar P_l^m}{{\rm d}\theta}
  +\frac{m^2}{\sin^2\theta}\,\bar P_l^m,\nonumber\\
  \mathcal B_l^m=\frac{1}{\sin\theta}\left(\frac{{\rm d}\bar P_l^m}{{\rm d}\theta}-\cot\theta\,\bar P_l^m\right).
  \label{eq:ops}
\end{gather}
Table~\ref{tab:channels} lists the functionals. For $\Gamma_{\theta\theta}-\Gamma_{\phi\phi}$ the radial terms of the
two components cancel, so the difference, unlike either component alone, has the form of
eq.~(\ref{eq:channel}), with the colatitude operator $\mathcal A_l^m$. We denote by $n_c$ the number of
functionals requested together, for example $n_c=3$ for $\mathbf B$ and $n_c=8$ for $\mathbf B$ and
$\nabla\mathbf B$. The functions $\bar P_l^m/\sin\theta$, $\mathcal A_l^m$ and $\mathcal B_l^m$ appear to be
singular at the poles, but they are not: $\bar P_l^m/\sin\theta$ and $\mathcal B_l^m$ occur only with
$D_c=\partial_\phi$, which removes the order $m=0$, and eq.~(\ref{eq:opsQR}) in Section~\ref{sec:trigpoly} evaluates
all five without dividing by $\sin\theta$.

\subsection{Irreducible components and their mean squares}
\label{sec:vsh}

At an evaluation point the radial direction $\hat{\mathbf r}$ depends only on the point, but the
horizontal directions $\hat{\boldsymbol\theta}$ and $\hat{\boldsymbol\phi}$ also depend on the orientation
of the coordinate system. The models considered in this paper use geocentric coordinates with the pole on Earth's
rotation axis, but geomagnetic coordinates, with the pole on the dipole axis, or any other rotated system
would serve as well. Rotating the coordinate system rotates $\hat{\boldsymbol\theta}$ and
$\hat{\boldsymbol\phi}$ about $\hat{\mathbf r}$ through some angle $\xi$ and mixes the horizontal components. Under this rotation $V$, $g_r$ and $\Gamma_{rr}$ are unchanged, the pairs
$\mathbf g_h=(g_\theta,g_\phi)$ and $(\Gamma_{r\theta},\Gamma_{r\phi})$ rotate through $\xi$, and the
horizontal shear $(\Gamma_{\theta\theta}-\Gamma_{\phi\phi},\,2\Gamma_{\theta\phi})$ rotates through $2\xi$. The
rest of the horizontal block of $\boldsymbol\Gamma$, $\frac12(\Gamma_{\theta\theta}+\Gamma_{\phi\phi})$
times the identity, is unchanged by the rotation and, since $\boldsymbol\Gamma$ is trace-free, equals
$-\frac12\Gamma_{rr}$ times the identity, so it is not a separate irreducible component. Each of these sets mixes only among its own
members and cannot be split further (in group theory, it carries an irreducible representation of the
rotations), so we call it an \emph{irreducible component} $q$ of the output. These are the groupings of
\citet{RummelvanGelderen1992}. The functionals of an irreducible component (Table~\ref{tab:channels})
share a radial power $p$ and a degree factor $\alpha_l$. Its magnitude at a point is the length of the
vector its members form,
\begin{equation}
  |f_q|^2=\sum_{c\in q}\gamma_c\,f_c^2,
  \label{eq:fq}
\end{equation}
where $f_c$ are its functionals (eq.~\ref{eq:channel}), with $\gamma_c=4$ for $\Gamma_{\theta\phi}$ and
$\gamma_c=1$ otherwise; for $\mathbf g_h$ it is $g_\theta^2+g_\phi^2$. For the shear, take a stretch along
$\hat{\boldsymbol\theta}$: $\Gamma_{\theta\theta}=-\Gamma_{\phi\phi}=1$, $\Gamma_{\theta\phi}=0$. With the
horizontal axes rotated by $45^\circ$ the same stretch reads $\Gamma_{\theta\theta}=\Gamma_{\phi\phi}=0$,
$\Gamma_{\theta\phi}=\pm1$. Both readings give $|f_q|=2$, and the pair has rotated from $(2,0)$ to $(0,\pm2)$,
through $90^\circ$ for a $45^\circ$ rotation of the axes: this is the $2\xi$ above. Since a rotation changes the
direction of this vector but not its length, $|f_q|$ does not depend on the orientation of the
coordinate system, and the accuracy requirement (Section~\ref{sec:requirement}) and the weights of the radial
separation (Section~\ref{sec:weights}) are set for each irreducible component relative to its own
magnitude.

Let $s$ be the multiple of $\xi$ through which an irreducible component $q$ rotates: 0 for the scalars $V$,
$g_r$ and $\Gamma_{rr}$, 1 for the horizontal vectors $\mathbf g_h$ and $(\Gamma_{r\theta},\Gamma_{r\phi})$, and 2 for the
horizontal shear. It is also the number of horizontal indices of the component, and it sets the sign
that a functional takes across a pole (eq.~\ref{eq:spinsym}). In the terminology of
\citet{NewmanPenrose1966}, the complex combinations of these components, such as $g_\theta\pm i\,g_\phi$,
are spin-weighted functions of spin weight $\pm s$, as used in cosmology \citep{HuffenbergerWandelt2010}.

Different degrees and orders are orthogonal, so each degree adds to the mean square of an irreducible component the
model's power at that degree, $\|C_l\|^2$ (eq.~\ref{eq:Cl}), times
a gain $\alpha_l^2\lambda_{s,l}$:
\begin{equation}
  \bigl\langle|f_q|^2\bigr\rangle(r)=\sum_l u^{2(l+p)}\,W_{q,l}^2,\quad
  W_{q,l}^2=\alpha_l^2\,\lambda_{s,l}\,\|C_l\|^2 .
  \label{eq:Wq}
\end{equation}
Here $\lambda_{s,l}=(l+s)!/(l-s)!$ is the mean square of a degree-$l$ irreducible component with $s$
horizontal indices, relative to that of the scalar one (Appendix~\ref{app:gains}): $\lambda_{0,l}=1$,
$\lambda_{1,l}=l(l+1)$ and $\lambda_{2,l}=(l-1)\,l\,(l+1)(l+2)$. The gain is constant for the potential and grows with the degree for its
derivatives: it is about $l^2$ for first derivatives and about $l^4$ for second derivatives. The radial separation (Section~\ref{sec:radial}) is weighted by the $W_{q,l}$, each normalized by the root mean
square of its irreducible component, so that it is accurate for every irreducible component relative to
that component's own size rather than for the field as a whole; Section~\ref{sec:svd} (Table~\ref{tab:weights}) compares this choice with weights from the whole vector and
with equal weights.

\begin{figure*}
\centering
\includegraphics[width=0.85\textwidth]{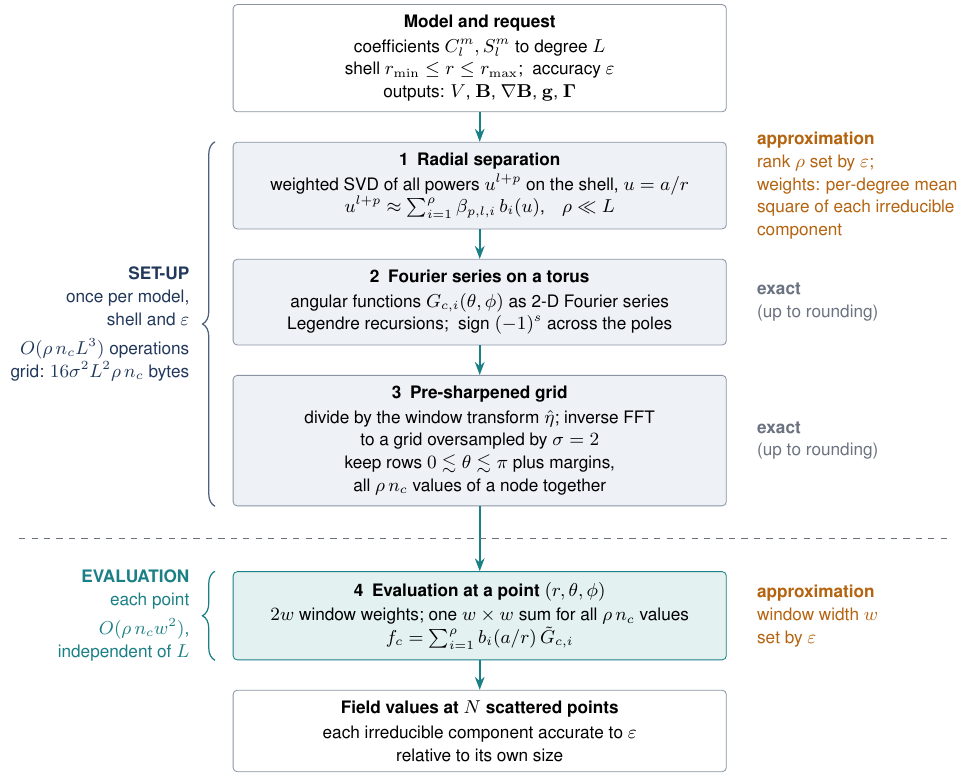}
\caption{Overview of the method. Steps 1--3 are the set-up; step 4 is repeated for each point. Only steps
1 and 4 are approximations, and the tolerance $\varepsilon$ sets both, through the rank $\rho$ of the radial separation and the window width $w$.}
\label{fig:overview}
\end{figure*}

\subsection{Accuracy requirement}
\label{sec:requirement}

The irreducible components of a field can differ greatly in size. For gravity the degree-0 term, whose acceleration has magnitude $GM/r^2$, dominates the radial acceleration, and the horizontal acceleration is at most about $2\times10^{-3}$ of it, almost all from the Earth's flattening; for the gradient tensor the
radial--radial component dominates. An error requirement on the whole vector, or on the largest component,
would therefore allow errors in the smaller irreducible components that are large relative to their own size. We instead
require, for every irreducible component $q$ and a user-chosen tolerance $\varepsilon$,
\begin{equation}
  \bigl|\tilde f_q-f_q\bigr|\le\varepsilon\,\max_{\rm shell}|f_q|
  \quad\text{at every point of the shell},
  \label{eq:requirement}
\end{equation}
where $\tilde f_q$ is the computed value and $|\cdot|$ is the magnitude of eq.~(\ref{eq:fq}). These sizes do not depend on the orientation of the coordinate system, so neither does the requirement, and every irreducible component is accurate relative to its own size. The requirement applies throughout
the shell, not only at the requested points: the set-up does not depend on the points, and its grid serves
any number of them. Eq.~(\ref{eq:requirement}) is a target: the implementation must characterize how closely that target is met (Section~\ref{sec:accuracy}).

\section{Overview of the Method}
\label{sec:overview}

Each term of eq.~(\ref{eq:channel}) is a product of a radial factor and an angular factor,
\begin{equation}
  \underbrace{u^{l+p}}_{\text{radius}}\;\times\;
  \underbrace{\alpha_l\,\Theta_c\!\left[\bar P_l^m\right]\!(\theta)\,
  D_c\!\left[C_l^m\cos m\phi+S_l^m\sin m\phi\right]}_{\text{angles}},
  \label{eq:product}
\end{equation}
but the radial factor differs for every degree. The method removes this coupling and then evaluates
the angular sums with a precomputed non-uniform FFT. It has four steps (Fig.~\ref{fig:overview}). Steps
1--3 are a set-up, done once for a given model, shell and tolerance; step 4 is repeated for each point.

\emph{Step 1: radial separation} (Section~\ref{sec:radial}). Only three radial powers occur, $p=1$, 2
and 3 (Table~\ref{tab:channels}), identical across the functionals of a given irreducible component. For every degree
$l$ and power $p$, the radial factor $u^{l+p}$ is approximated on $[u_{\min},u_{\max}]$ by a combination of
the same few functions $b_1(u),\ldots,b_\rho(u)$, with $\rho$ much smaller than the maximum degree $L$:
\begin{equation}
  u^{l+p}\approx\sum_{i=1}^{\rho\,\ll\,L}\beta_{p,l,i}\,b_i(u).
  \label{eq:radapprox}
\end{equation}
Only the coefficients $\beta_{p,l,i}$ depend on $l$ and $p$. The functions $b_i$
are the orthonormal functions that best fit, in a weighted mean square over the shell, all the radial
factors $u^{l+p}$ that occur: they come from a singular value decomposition of the factors sampled at
Chebyshev nodes across the shell, each weighted by how much degree $l$ contributes to the outputs
(eqs~\ref{eq:Wq} and \ref{eq:Wbar}). The nodes depend on the model and the shell, not on the evaluation points, and
the $b_i$ are stored as Chebyshev series, so they can be evaluated at any radius in it. Substituting
eq.~(\ref{eq:radapprox}) into eq.~(\ref{eq:channel}) leaves the radius only in the $b_i(u)$, which do not
depend on $l$ or $m$; all dependence on $l$ and $m$ moves into the angular functions:
\begin{equation}
  f_c(r,\theta,\phi)\approx\sum_{i=1}^{\rho}b_i(u)\,G_{c,i}(\theta,\phi),
  \label{eq:separated}
\end{equation}
with
\begin{multline}
  G_{c,i}(\theta,\phi)=\sum_{l,m}\beta_{p,l,i}\,\alpha_l\,\Theta_c\!\left[\bar P_l^m\right]\!(\theta)\\
  \times D_c\!\left[C_l^m\cos m\phi+S_l^m\sin m\phi\right],
  \label{eq:Gci}
\end{multline}
where $p$ is the radial power of functional $c$.
Each $G_{c,i}$ contains only degrees up to $L$, like the model itself, which is what lets step 2 write
it exactly as a finite Fourier series. There are $\rho\,n_c$ of them, one for each radial function and each of the $n_c$ requested
functionals (e.g. $n_c=3$ for $\mathbf B$); the set-up cost and the memory grow with their number.

\emph{Step 2: Fourier series on a torus} (Section~\ref{sec:fourier}). A finite Fourier series
in $\theta$ needs a smooth periodic function, but the colatitude runs only from 0 to $\pi$. We therefore
let $\theta$ continue past the south pole, from 0 to $2\pi$: going over a pole continues along the
opposite meridian, so $(2\pi-\theta,\phi+\pi)$ is the same physical point as $(\theta,\phi)$. With both angles running from
0 to $2\pi$, $(\theta,\phi)$ are coordinates on a torus that covers the sphere twice. The
horizontal unit vectors $\hat{\boldsymbol\theta}$ and $\hat{\boldsymbol\phi}$ both reverse there, so a
component with $s$ horizontal indices takes $(-1)^s$ times its value at $(\theta,\phi)$
(Section~\ref{sec:trigpoly}). With this sign, each $G_{c,i}$ is exactly a finite Fourier series in both
angles, of degree at most $L$ in $\theta$ and $M$ in $\phi$:
\begin{equation}
  G_{c,i}(\theta,\phi)=\operatorname{Re}\sum_{m=0}^{M}\sum_{|k|\le L}\hat G_{c,i}[k,m]\,e^{i(k\theta+m\phi)}.
  \label{eq:fourier}
\end{equation}
Summing eq.~(\ref{eq:fourier}) at each point would cost $O(LM)$ terms, no fewer than the original sum.
Instead, the series is evaluated once, at set-up, on a grid, and step 4 interpolates the value at each
point from nearby grid values. To build the grid, Legendre recursions first evaluate $G_{c,i}$ at just
enough equally spaced colatitudes around the full circle $0\le\theta<2\pi$ to determine the series, and an
FFT gives $\hat G_{c,i}[k,m]$.

\emph{Step 3: pre-sharpened grid} (Section~\ref{sec:grid}). The samples of step 2 are too sparse for a
narrow interpolation, so step 3 makes a finer grid from the coefficients, with $n_f\times n_f$ nodes $(\theta_\mu,\phi_\nu)=(\mu h,\nu h)$ with spacing $h=2\pi/n_f$, where
$n_f$ is $\sigma(2L+1)$ rounded up to a size suited to the FFT (Section~\ref{sec:window}), and the
oversampling $\sigma=2$ gives twice as many nodes in each direction as
the series needs.

The interpolation weights the nodes near a point with a smooth window $\eta$, $w$ grid steps wide, so that each point receives contributions from the
$w\times w$ nearest nodes, which we also call its window. A
weighted average of nearby values smooths the series: it multiplies each term $e^{i(k\theta+m\phi)}$ by
$\hat\eta(k)\,\hat\eta(m)$, where $\hat\eta$ is the Fourier transform of the window. The series occupies the band $|k|\le L$,
$|m|\le M$, but sampling it on the grid also creates copies of the band shifted by multiples of $n_f$, its
aliases, which the weighted average lets back in, each multiplied by $\hat\eta$ at its own frequency. A
smooth window is used, rather than linear interpolation between neighbors, because its transform falls off
so fast beyond the band that a window a few grid steps wide already brings the aliases below the tolerance. To undo the smoothing in advance, each coefficient is divided by
$\hat\eta(k)\,\hat\eta(m)$, and an inverse FFT gives the pre-sharpened grid values
\begin{equation}
  \check G_{c,i}[\mu,\nu]=\operatorname{Re}\sum_{m=0}^{M}\sum_{|k|\le L}
  \frac{\hat G_{c,i}[k,m]}{\hat\eta(k)\,\hat\eta(m)}\,e^{i(k\theta_\mu+m\phi_\nu)} .
  \label{eq:Gcheck}
\end{equation}
We use the window of \citet{Barnett2019},
\begin{equation}
  \eta(x)=\exp\Bigl[\zeta\Bigl(\sqrt{1-(2x/wh)^2}-1\Bigr)\Bigr],\qquad |x|\le wh/2,
  \label{eq:es}
\end{equation}
and zero outside, with a shape parameter $\zeta$ set by the width (Section~\ref{sec:window}). Plotted against $2x/(wh)$, the square
root is a semicircle, hence their name for it, the `exponential of semicircle'. Its aliasing error falls
with the width at a rate arbitrarily close to the fastest known, that of the Kaiser--Bessel window, and it
costs one square root and one exponential.
Steps 3 and 4 together are a type-2
NUFFT \citep{DuttRokhlin1993,GreengardLee2004,Barnett2019}, the standard way to evaluate a Fourier series
at scattered points; the difference is that its FFT is done once, at set-up, rather than at every
evaluation.

\emph{Step 4: evaluation at a point} (Section~\ref{sec:eval}). For a point $(r,\theta,\phi)$, the
$2w$ window values are computed and one weighted sum over the $w\times w$ nearest nodes gives all $\rho\,n_c$
functions at once,
\begin{gather}
  \tilde G_{c,i}(\theta,\phi)=h^2\!\!\sum_{(\mu,\nu)\in N_w(\theta,\phi)}\!\!
  \eta(\theta-\theta_\mu)\,\eta(\phi-\phi_\nu)\,\check G_{c,i}[\mu,\nu],\nonumber\\
  f_c\approx\sum_{i=1}^{\rho}b_i(a/r)\,\tilde G_{c,i}(\theta,\phi),
  \label{eq:windowsum}
\end{gather}
where $N_w(\theta,\phi)$ is the block of $w\times w$ nodes nearest the point, outside which $\eta$ is zero.
Because of the division by $\hat\eta$ in step 3, $\tilde G_{c,i}$ differs from $G_{c,i}$ only by
aliasing terms that the oversampling and the window make smaller than the tolerance.

For a fixed set of points, the method is one linear map from the coefficients
$\mathbf c=(C_l^m,S_l^m)$ to the outputs $\mathbf f$,
\begin{equation}
  \mathbf f= S\, F^{-1} P\,\Lambda\, R\,\mathbf c,
  \label{eq:factor}
\end{equation}
where $R$ is the radial separation (step 1), $\Lambda$ the Legendre-to-Fourier conversion
(step 2), $P$ the diagonal pre-sharpening and $F^{-1}$ the inverse FFT (step 3), and
$S$ the sparse window sum and radial combination (step 4). $\Lambda$, $P$ and $F^{-1}$ are exact up to
rounding; only $R$, through the rank $\rho$, and $S$, through the window width $w$, are approximations.
Both are chosen from the one accuracy parameter $\varepsilon$, which in double-precision arithmetic can be set as low
as $10^{-12}$ at all altitudes, including Earth's topographic surface, and as low as $10^{-13}$ on satellite shells (Section~\ref{sec:accuracy}; below a
floor that depends on the model and the shell, potsynth reports the bound it reached,
Appendix~\ref{sec:rhoselect}): $\rho$ from a bound on the largest error of each irreducible component in the shell
(Section~\ref{sec:svd}), and $w$ from measured errors (Section~\ref{sec:window}). The set-up costs $O(\rho\,n_cL^3)$ operations, dominated by the Legendre
sums of step 2, and the grid takes about $16\sigma^2L^2\rho\,n_c$ bytes (eq.~\ref{eq:memory}); the
evaluation costs $O(\rho\,n_cw^2)$ operations per point, independent of $L$. At high degree, the memory of the grid
can limit how many functionals are requested together (Section~\ref{sec:storage}).

Only step 1 uses the fact that the field is the gradient of an internal potential. Steps 2 to 4 apply
unchanged to any field expanded in scalar or vector spherical harmonics whose radial dependence is given
by a small set of functions of the radius, such as a vector field with a toroidal part known at a set of radial
nodes; Appendix~\ref{app:vshfield} describes this case.

\section{Radial Separation}
\label{sec:radial}

Step 1 replaces the radial factors $u^{l+p}$, one for each degree $l$ and each radial power $p$ that the
requested functionals use, by combinations of a small set of functions $b_i(u)$ (eq.~\ref{eq:radapprox}).
This section explains why so few functions suffice (Section~\ref{sec:compress}), how much each factor matters
(Section~\ref{sec:weights}), how they are computed and how accurate they are (Section~\ref{sec:svd}, with the details in
Appendix~\ref{app:radial}), and how they compare with a Taylor series in height
(Section~\ref{sec:taylor}).

\begin{figure*}
\centering
\includegraphics[width=\textwidth]{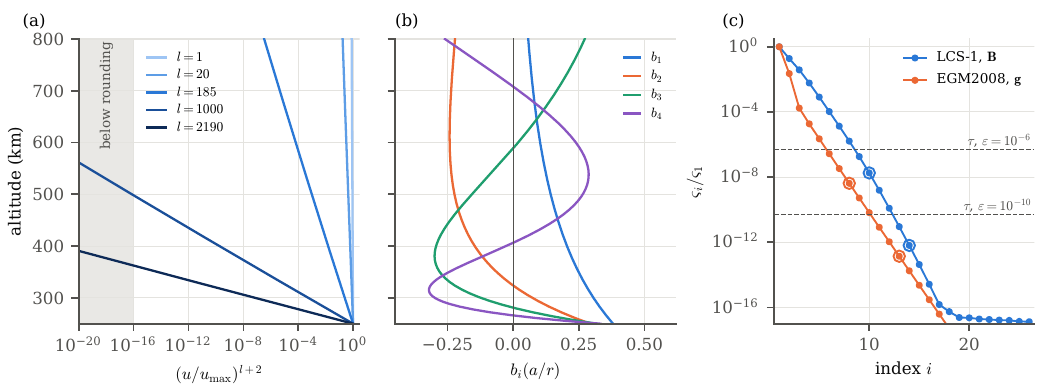}
\caption{Radial separation on the satellite shell from 250 to 800~km altitude; altitude is the vertical
axis of (a) and (b). (a) The radial factors $u^{l+p}$ of $\mathbf B$ and $\mathbf g$ ($p=2$), $u=a/r$, for
a few degrees, normalized to one at the bottom of the shell. Since $u^{l+p}=e^{(l+p)\ln u}$, they are
straight lines on this scale that differ only in slope. Values below $10^{-16}$ (shaded) are below
double-precision rounding; the factors of degrees 1000 and 2190 fall below it at 498 and 362~km. (b) The first four radial functions $b_i$ of LCS-1
for $\varepsilon=10^{-10}$; $b_i$ has $i-1$ zeros in the shell. (c) The singular values $\varsigma_i$ of
the weighted radial factors, relative to the largest, for the magnetic field $\mathbf B$ of LCS-1 and the
acceleration $\mathbf g$ of EGM2008: each added function gains about a factor of ten. Dashed lines: the level $\tau=\varepsilon/2$ of eq.~(\ref{eq:rank}) for $\varepsilon=10^{-6}$ and
$10^{-10}$, below which singular values could be dropped with the root mean square over the shell still
within $\tau$. Circles: the number of functions $\rho$ used, which meets the tolerance at
every point of the shell and so is two (LCS-1) and three (EGM2008) more (Section~\ref{sec:svd}). The values
continue below $10^{-16}$, the rounding level of double precision, because the decomposition is computed in
double-double arithmetic (Appendix~\ref{sec:basisfns}).}
\label{fig:radialbasis}
\end{figure*}

\subsection{Why so few functions suffice}
\label{sec:compress}

\begin{figure*}
\centering
\includegraphics[width=\textwidth]{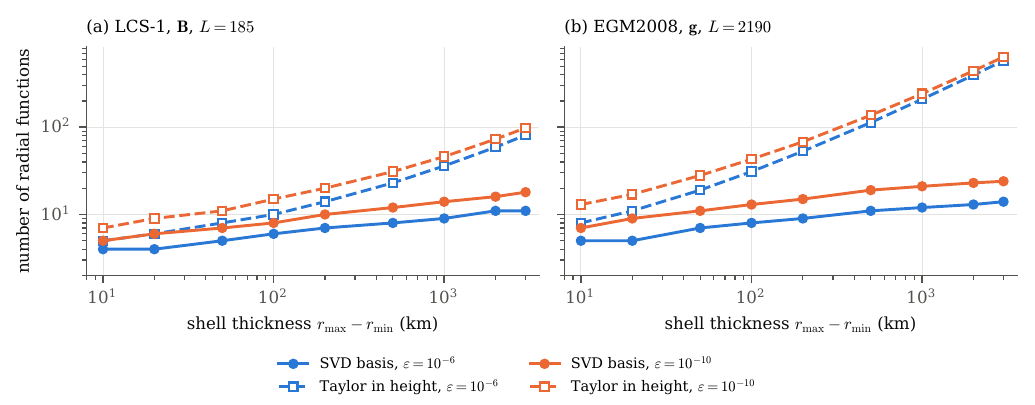}
\caption{Number of radial functions needed for the radial approximation to meet a tolerance
$\varepsilon$, for (a) the magnetic field $\mathbf B$ of LCS-1 and (b) the acceleration $\mathbf g$ of
EGM2008, on shells from the reference sphere $r=a$ to $r=a+(r_{\max}-r_{\min})$. Solid lines: SVD basis of
Section~\ref{sec:svd}; dashed lines: Taylor series in height about the middle of the shell. A count is the
smallest number of functions for which the root-mean-square error over the sphere of every irreducible component (radial and
horizontal), maximized over the shell, is at most $\varepsilon$ times the largest root mean square of
that component in the shell. The number of functions selected by the method (Section~\ref{sec:svd}),
which bounds the maximum error rather than the root mean square, is 1 to 4 larger than the SVD count shown for
LCS-1 and 2 to 9 larger for EGM2008, most on the thick shells.}
\label{fig:radialterms}
\end{figure*}

All evaluation points lie in the interval $u_{\min}\le u\le u_{\max}$ (Section~\ref{sec:potential}).
Measured by $z=\ln(u_{\max}/u)$, from 0 at the bottom of the shell to $\ln(r_{\max}/r_{\min})$ at the
top, every factor is a decaying exponential, $u^{l+p}=u_{\max}^{l+p}\,e^{-(l+p)z}$, and the degree changes
only its rate (Fig.~\ref{fig:radialbasis}a). Exponentials of nearby rates are nearly equal, so the whole
family lies close to combinations of a small set of functions: each added function gains about a factor of ten
in accuracy (Fig.~\ref{fig:radialbasis}c). At $\varepsilon=10^{-6}$, 4 to 11 functions replace the 185
factors of LCS-1, with a root-mean-square error over the sphere within the tolerance at every radius,
and 5 to 14 the 2190 of EGM2008, for shells from 10 to 3000~km thick (Fig.~\ref{fig:radialterms}).
Bounding the largest error, as the method does, takes 1 to 4 more functions for LCS-1 and 2 to 9 more
for EGM2008 (Section~\ref{sec:svd}). Which functions are best, and how accurately each factor must be represented,
depends on the model: a degree with small coefficients contributes little to the field, so its radial
factor need not be as accurate as that of a dominant degree.

One set of functions serves all the requested functionals, so that at a point the $\rho$ values
$b_i(a/r)$ are computed once and used for every output (eq.~\ref{eq:windowsum}). Every radial power that
occurs ($p=1$ for $V$, 2 for $\mathbf B$ and $\mathbf g$, 3 for the gradient tensors) contributes its
factors $u^{l+p}$, each with its own coefficients $\beta_{p,l,i}$.

\subsection{How much each factor matters}
\label{sec:weights}

Suppose each radial factor $u^{l+p}$ is replaced by an approximation that is in error by $e_{p,l}(u)$. For an irreducible component $q$ with radial power $p$, the same orthogonality as in eq.~(\ref{eq:Wq}) gives the mean
square of the resulting error over the sphere of radius $r$:
\begin{equation}
  \bigl\langle|\delta f_q|^2\bigr\rangle(r)=\sum_l W_{q,l}^2\,e_{p,l}(u)^2
  \label{eq:qerr}
\end{equation}
Each degree contributes on its own: the error in its factor, $e_{p,l}(u)$, is multiplied by $W_{q,l}$, the
size of that degree's contribution to $q$ on the reference sphere (eq.~\ref{eq:Wq}). An error in a factor
therefore matters only as much as its degree contributes to the field.

The requirement of eq.~(\ref{eq:requirement}) asks for each irreducible component to be accurate relative to its own
size, so we normalize each irreducible component separately,
\begin{equation}
  \hat W_{q,l}=\frac{W_{q,l}}{\sqrt{\sum_{l'}W_{q,l'}^2}},
  \label{eq:What}
\end{equation}
where the denominator is the root mean square of $q$ on the reference sphere (eq.~\ref{eq:Wq} with
$r=a$). Several irreducible components can share a power ($B_r$ and $\mathbf B_h$ both have
$p=2$), so each factor $u^{l+p}$ gets the largest normalized weight among them:
\begin{equation}
  \bar W_{p,l}=\max_{q\ \text{with power}\ p}\hat W_{q,l}.
  \label{eq:Wbar}
\end{equation}
The weights are computed from the coefficients in $O(n_cL^2)$ operations with eq.~(\ref{eq:Wq}). The radial
separation depends on the model only through these weights, so the radial functions are adapted to the
spectrum of the model they are built for.

\emph{Gravity.} For a complete gravity model the irreducible components differ greatly in size. The degree-0 term, $C_0^0=1$, dominates the radial acceleration (all but $2\times10^{-6}$ of $\langle g_r^2\rangle(a)$ for
EGM2008) but adds nothing to the horizontal acceleration, which comes almost entirely from the flattening
term $C_2^0$ (Section~\ref{sec:requirement}). After normalization, the weights of
$\mathbf g_h$ exceed those of $g_r$ by a factor of 690 to 840 at every degree $l\ge2$, so
eq.~(\ref{eq:Wbar}) takes them at every degree except $l=0$. A weight built from the whole vector,
$(W_{r,l}^2+W_{h,l}^2)^{1/2}$, would instead follow $g_r$, and would control the error of $\mathbf g_h$ only
relative to $|\mathbf g|$; Section~\ref{sec:svd} shows what this costs.

\emph{Magnetic field.} For $\mathbf B$ the choice matters little. $B_r$ and $\mathbf B_h$ share $p=2$, and
in Schmidt-normalized coefficients, with $\mathcal G_l^2=\sum_m[(g_l^m)^2+(h_l^m)^2]=(2l+1)\|C_l\|^2$,
\begin{equation}
  W_{r,l}^2=\frac{(l+1)^2}{2l+1}\,\mathcal G_l^2,\qquad
  W_{h,l}^2=\frac{l(l+1)}{2l+1}\,\mathcal G_l^2,
  \label{eq:magW}
\end{equation}
and the ratio $W_{h,l}/W_{r,l}=\sqrt{l/(l+1)}$ is close to one except at the lowest degrees, so per-component and
whole-vector weights nearly coincide.

\subsection{Weighted SVD and the error bound}
\label{sec:svd}

\begin{table*}
\caption{Effect of the radial weights for the acceleration $\mathbf g$ of EGM2008 ($L=2190$). The
radial basis is computed with three weightings of the SVD: the weights $W_{q,l}$ of the method, one per irreducible component,
eq.~(\ref{eq:Wq}); one weight per degree from the mean square of the whole vector $\mathbf g$; and
equal weights for all degrees. For each tolerance $\varepsilon$, $\rho$ is the number of radial
functions selected as in Section~\ref{sec:svd}, with the weights of each row in place of those of the
method, and the errors are the bounds of eq.~(\ref{eq:rankcheck}) on the largest radial error of the
radial ($g_r$) and horizontal ($\mathbf g_h$) irreducible components, each relative to the largest root
mean square of that component in the shell, evaluated with the weights of the method at 801 radii across
the shell. Bounds in bold exceed $\varepsilon$. For LCS-1 the three weightings select the same $\rho$.}
\label{tab:weights}
\begin{tabular}{@{}llrllrll}
\hline
 & & \multicolumn{3}{c}{$\varepsilon=10^{-6}$} & \multicolumn{3}{c}{$\varepsilon=10^{-10}$}\\
Shell & Weights & $\rho$ & $g_r$ & $\mathbf g_h$ & $\rho$ & $g_r$ & $\mathbf g_h$\\
\hline
250--800~km & per component & 8 & $3.8\times10^{-10}$ & $3.4\times10^{-7}$ & 13 & $1.9\times10^{-14}$ & $1.8\times10^{-11}$\\
 & whole vector & 5 & $1.4\times10^{-7}$ & $\mathbf{1.2\times10^{-4}}$ & 10 & $7.3\times10^{-12}$ & $\mathbf{6.6\times10^{-9}}$\\
 & equal & 11 & $2.7\times10^{-10}$ & $1.3\times10^{-9}$ & 16 & $9.5\times10^{-15}$ & $5.4\times10^{-14}$\\[3pt]
0--500~km & per component & 18 & $2.2\times10^{-10}$ & $1.9\times10^{-7}$ & 25 & $2.2\times10^{-14}$ & $1.8\times10^{-11}$\\
 & whole vector & 12 & $3.1\times10^{-7}$ & $\mathbf{2.6\times10^{-4}}$ & 20 & $1.7\times10^{-11}$ & $\mathbf{1.5\times10^{-8}}$\\
 & equal & 21 & $7.6\times10^{-10}$ & $3.3\times10^{-9}$ & 28 & $5.4\times10^{-14}$ & $2.9\times10^{-13}$\\
\hline
\end{tabular}
\end{table*}

We build the functions with a singular value decomposition, which bounds the mean-square error of every
irreducible component by the singular values left out, and then choose their number $\rho$ from a stricter
bound on the largest error.

The functions are computed from samples of the factors at $J+1$ Chebyshev nodes $u_j$ across the shell
(Appendix~\ref{sec:discrete}). We put the weighted samples into one matrix, with a row for each pair $(p,l)$
and a column for each node,
\begin{equation}
  X_{(p,l),j}=\bar W_{p,l}\;u_j^{\,l+p}\,\sqrt{\omega_j},
  \label{eq:X}
\end{equation}
where the quadrature weights $\omega_j$ make the sum of squares of a row proportional to the mean square of
that factor over the shell (eq.~\ref{eq:quad}, Appendix~\ref{sec:discrete}). A set of $\rho$ functions with their coefficients is the same
thing as a matrix of rank $\rho$: for the approximation of eq.~(\ref{eq:radapprox}), with error
$e_{p,l}(u)=u^{l+p}-\sum_i\beta_{p,l,i}\,b_i(u)$, the corresponding matrix $\tilde X$ has rank at most
$\rho$, and
\begin{equation}
  \|X-\tilde X\|_F^2=\sum_{(p,l)}\bar W_{p,l}^2\sum_{j=0}^{J}\omega_j\,e_{p,l}(u_j)^2,
  \label{eq:objective}
\end{equation}
the weighted mean square of all the radial errors. By the Eckart--Young theorem \citep{EckartYoung1936},
truncating the singular value decomposition $X=U\,\Sigma\,Z^{\sf T}$, with singular values
$\varsigma_1\ge\varsigma_2\ge\cdots\ge0$, after $\rho$ terms gives the best such approximation: no other
set of $\rho$ functions has a smaller weighted mean-square error, and that error is the sum of the squares
of the singular values left out,
\begin{equation}
  \min\|X-\tilde X\|_F^2=\sum_{i>\rho}\varsigma_i^2 .
  \label{eq:eckart}
\end{equation}
The functions $b_i$ follow from the right singular vectors, and the coefficients $\beta_{p,l,i}$ from
projecting each factor onto them (Appendix~\ref{sec:basisfns}, eq.~\ref{eq:extract}).

\emph{Error bound.} Dividing eq.~(\ref{eq:qerr}) by $\langle|f_q|^2\rangle(a)$ and using
$\hat W_{q,l}\le\bar W_{p,l}$, eqs~(\ref{eq:objective}) and (\ref{eq:eckart}) give, for every
irreducible component $q$,
\begin{equation}
  \frac{\sum_j\omega_j\bigl\langle|\delta f_q|^2\bigr\rangle(a/u_j)}{\bigl\langle|f_q|^2\bigr\rangle(a)}
  \;\le\;\sum_{i>\rho}\varsigma_i^2 ,
  \label{eq:bound}
\end{equation}
with the mean squares taken at the radii $a/u_j$ of the nodes. One radial basis thus bounds the
mean-square error of every irreducible component, each relative to its own size; and since the $W_{q,l}$ do
not depend on the orientation of the coordinate system, neither does the bound. It holds only for complete
irreducible components. A single horizontal component, such as $g_\theta$ alone, depends on the orientation
of the coordinates, and its degrees are not orthogonal: their cross terms cancel only against those of
$g_\phi$. The gravity and magnetic interfaces of potsynth therefore
request all outputs as the complete irreducible components of Table~\ref{tab:channels}.

\emph{Mean square or maximum.} Eq.~(\ref{eq:bound}) bounds a mean square over the sphere and the shell,
relative to the size of $q$ at $r=a$. The requirement of eq.~(\ref{eq:requirement}) concerns the largest error at
any point, relative to the size of $q$ in the shell, and a number of functions chosen from the singular
values alone does not meet it: for EGM2008 on a GOCE shell, keeping the singular values above a fraction
$\varepsilon/2$ of the largest one left the error of the radial--horizontal and shear components of
$\boldsymbol\Gamma$ at $2.6\,\varepsilon$ for $\varepsilon=10^{-6}$. A bound on the root mean square over the sphere at every radius of the shell, rather than on
the mean square over the whole shell, meets the tolerance on satellite shells, but not over mountains on Earth's topographic
surface, where the short-wavelength part of a gravity model is concentrated (Section~\ref{sec:accuracy}).
We therefore choose $\rho$ from a bound on the largest error, with the tolerance
\begin{equation}
  \tau=\max(\varepsilon/2,\,10^{-16}),
  \label{eq:rank}
\end{equation}
which leaves the other half of the error budget $\varepsilon$ to the window (steps 3 and 4).

The bound follows in three steps. First, by the addition theorem for spin-weighted spherical harmonics
\citep{Goldberg1967}, the harmonics ${}_sY_l^m$ of spin weight $s$ and degree $l$, normalized to
unit integral over the sphere, satisfy $\sum_m|{}_sY_l^m(\theta,\phi)|^2=(2l+1)/4\pi$ at every point, so by
the Cauchy--Schwarz inequality the part of degree $l$ of an irreducible component is nowhere larger than
$\sqrt{2l+1}$ times its root mean square over the sphere, whatever its coefficients. The same holds for its
error, whose root mean square is $W_{q,l}\,|e_{p,l}(u)|$ (eq.~\ref{eq:qerr}). Second, the error at a point
is at most the sum of these over the degrees. Third, the largest magnitude of $q$ in the shell is at least
its largest root mean square over a sphere in the shell. The radial part of the error therefore meets the
requirement of eq.~(\ref{eq:requirement}) with $\tau$ in place of $\varepsilon$ if, for every irreducible
component $q$ with radial power $p$,
\begin{multline}
  \max_u\,\sum_l\sqrt{2l+1}\,\hat W_{q,l}\,\bigl|e_{p,l}(u)\bigr|\\
  \le\;\tau\,\max_u\Bigl(\sum_l\hat W_{q,l}^2\,u^{2(l+p)}\Bigr)^{1/2},
  \label{eq:rankcheck}
\end{multline}
with both maxima over the shell. The left side is the worst case, in which the errors of all degrees reach
their largest values at the same point.

\emph{Number of functions.} We bound the left side of eq.~(\ref{eq:rankcheck}) for all
$\rho$ at once by the sum of the truncation error of the functions left out, the interpolation error
between the nodes and a bound on rounding (Appendix~\ref{sec:rhoselect}), and take the smallest $\rho$
for which this bound is within the right side for every irreducible component. None of these depends on $\varepsilon$, so $\rho$ cannot fall when the
tolerance is tightened, and none is a rounding residue, so the choice does not depend on the compiler or
the order of the arithmetic. Interpolation and rounding set a floor below which no number of functions
meets the bound; for a tolerance below it, potsynth reports the bound it reached and the smallest
tolerance the set-up supports (Appendix~\ref{sec:rhoselect}).
For EGM2008 the floor is about $3\times10^{-15}$ for $\mathbf g$ and $\boldsymbol\Gamma$ on the GOCE
shell, and $5\times10^{-13}$ on the topographic shell of Section~\ref{sec:accuracy}, where $u>1$ and the
highest degrees are largest.

Eq.~(\ref{eq:rankcheck}) is a bound and not an estimate. Measured on its own, with a window wide enough
($w=16$) that its error is negligible, at thousands of points on the top and bottom spheres of the
shell and within it, the largest radial error is 70 to 490 times smaller than the bound for
LCS-1 and EGM2008 on the satellite shells at $\varepsilon=10^{-6}$ and $10^{-10}$. For EGM2008 on the
topographic shell it is 1600 times smaller at $\varepsilon=10^{-6}$ and 20 times smaller at
$10^{-10}$. With the window width of Section~\ref{sec:window}, the error of the window therefore dominates
the measured errors. The price of the guarantee is a few functions: on the satellite shell the singular
values fall by about a factor of ten per function (Fig.~\ref{fig:radialbasis}c), so $\rho$ grows only
logarithmically with $1/\varepsilon$, from 10 to 14 for $\mathbf B$ of LCS-1, and from 8 to 13 for
$\mathbf g$ of EGM2008, as $\varepsilon$ goes from $10^{-6}$ to $10^{-10}$, two or three more than the
smallest number for which the root mean square meets $\varepsilon$ (Section~\ref{sec:taylor}). The
functions themselves are smooth polynomials in $u$ that vary most near the bottom of the shell, where the
high-degree factors are largest (Fig.~\ref{fig:radialbasis}b).

\emph{Effect of the weights.} Table~\ref{tab:weights} selects $\rho$ for $\mathbf g$ of EGM2008 with three
weightings: those of the method, whole-vector weights (Section~\ref{sec:weights}) and equal weights for all
degrees. With whole-vector weights, the selection stops too early,
and the bound on the largest error of $\mathbf g_h$, relative to its own size, exceeds $\varepsilon$ by a
factor of 66 to 260. Weights set for each irreducible component keep the bound of both at or below
$0.50\,\varepsilon$, the share of the radial step. Equal weights for all degrees also meet it, but spend
functions on degrees that contribute little and need more of them. For LCS-1 the three weightings select
the same $\rho$.

\subsection{Comparison with a Taylor series in height}
\label{sec:taylor}

The gradient approach of physical geodesy \citep{Moritz1980,Hirt2012} represents the radial dependence
by a Taylor series in height about a reference surface. For a sphere of radius $r_0$ and $x=(r-r_0)/r_0$,
\begin{equation}
  u^{\,l+p}=\Bigl(\frac{a}{r_0}\Bigr)^{l+p}\sum_{k=0}^{\infty}\binom{-(l+p)}{k}x^k .
  \label{eq:taylor}
\end{equation}
A series truncated after $\rho$ terms is itself a separation of the form of eq.~(\ref{eq:radapprox}), with
$b_i(u)=x^{i-1}$, and it too costs one angular synthesis per function. By eq.~(\ref{eq:eckart}), the SVD
basis is at least as good as any other with the same number of functions, in the norm of
eq.~(\ref{eq:objective}). Fig.~\ref{fig:radialterms} shows by how much. For each shell it gives the
smallest number of functions for which every irreducible component meets $\varepsilon$, in the
root-mean-square form of the requirement of eq.~(\ref{eq:requirement}), for the SVD basis and for a Taylor series about the middle of the
shell, which minimizes the largest $|x|$.

Whereas the number of SVD functions grows roughly logarithmically with the thickness of the shell
(Fig.~\ref{fig:radialterms}), the number of Taylor terms grows almost in proportion to the thickness and to
$L$, because the terms of eq.~(\ref{eq:taylor}) first grow, up to
$k\approx(l+p)|x|/(1-|x|)$, before they decay. At degree $L=2190$, a shell of 1000~km needs 209 Taylor terms at
$\varepsilon=10^{-6}$ and 242 at $10^{-10}$, against 12 and 21 SVD functions; a shell of 3000~km needs 578
and 638, against 14 and 24. On the 250--800~km shell, 8 and 11 SVD functions replace 20 and 28
Taylor terms for LCS-1, and 5 and 10 replace 13 and 26 for EGM2008. Expanding about the reference sphere $r_0=a$ itself, as is usual when the surface field is
synthesized on a grid, multiplies $\max|x|$ by
2.2 to 3.2 on these shells, and the number of terms grows accordingly. Expanded about $r_0=a$, below a satellite
shell, the series also loses accuracy to cancellation at high degree: its terms alternate in sign, and
their magnitudes add up to $(a/(2a-r))^{l+p}$, many orders of magnitude above the largest value of
$u^{l+p}$ in the shell. About the middle of the shell they stay below that value, and the SVD basis has
no such cancellation.

\emph{Approximating the field rather than the potential.} Each output's radial factor $u^{l+p}$ is
approximated directly, rather than approximating the potential's factor $u^{l+1}$ and differentiating.
Differentiating would give a field that is exactly curl-free, but its radial components would involve
$b_i'(u)$, which amplifies the radial error. With the same number of functions the direct approximation is
more accurate, at the price of a small, $\varepsilon$-controlled departure from an exact gradient field.

\section{Fourier Series on the Torus}
\label{sec:fourier}

After the radial separation, each output is a combination $\sum_ib_i(u)\,G_{c,i}(\theta,\phi)$ of the
angular functions of eq.~(\ref{eq:Gci}), which contain only degrees up to $L$. This section rewrites every $G_{c,i}$, exactly, as
the bivariate trigonometric polynomial of eq.~(\ref{eq:fourier}). The construction is the double
Fourier sphere method \citep{Merilees1973,Orszag1974,Townsend2016}, with the sign rule for spin-weighted
functions \citep{HuffenbergerWandelt2010,McEwenWiaux2011}. What this section adds is the five colatitude
operators of eq.~(\ref{eq:ops}), including the two second-derivative operators of the gradient tensor, in
the form of the recursion of \citet{HolmesFeatherstone2002}: that form proves the sign rule for each
operator and keeps them accurate at high degree.

\subsection{Longitude}
\label{sec:longitude}

The longitude dependence is already a Fourier series. With $d_c(m)=1$ for $D_c=1$ and $d_c(m)=im$
for $D_c=\partial_\phi$,
\begin{equation}
  D_c\!\left[C_l^m\cos m\phi+S_l^m\sin m\phi\right]=\operatorname{Re}\bigl[d_c(m)\,(C_l^m-iS_l^m)\,e^{im\phi}\bigr],
  \label{eq:lonfourier}
\end{equation}
so that
\begin{gather}
  G_{c,i}(\theta,\phi)=\operatorname{Re}\sum_{m=0}^{M}H_{c,i,m}(\theta)\,e^{im\phi},\nonumber\\
  H_{c,i,m}(\theta)=d_c(m)\sum_{l=\max(l_{\min},m)}^{L}\beta_{p,l,i}\,\alpha_l\,(C_l^m-iS_l^m)\,
  \Theta_c\!\left[\bar P_l^m\right]\!(\theta).
  \label{eq:Hm}
\end{gather}
Only the colatitude functions $H_{c,i,m}$ remain to be converted.

\subsection{Trigonometric polynomials on the torus}
\label{sec:trigpoly}

\begin{figure}
\centering
\includegraphics[width=\figcolwidth]{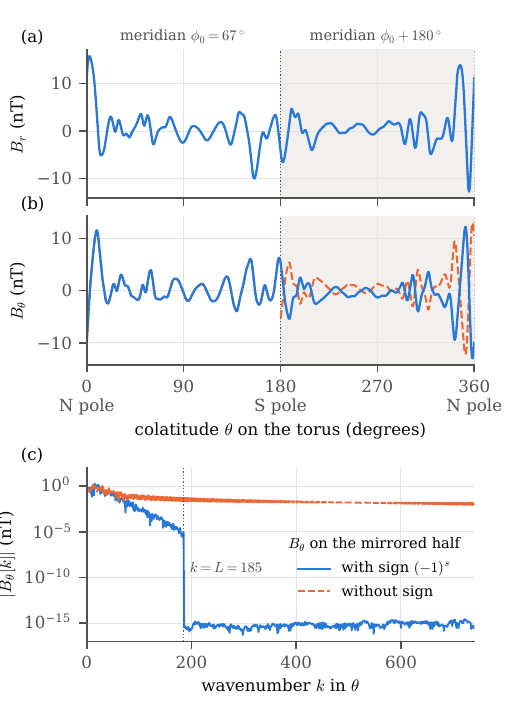}
\caption{LCS-1 at 400~km altitude along the great circle through both poles, as a function of the colatitude $\theta$ on the torus: the meridian $\phi_0=67^\circ$ for $0\le\theta\le180^\circ$, then the
meridian $\phi_0+180^\circ$ (shaded) back to the north pole, at colatitude $360^\circ-\theta$.
(a) The radial component $B_r$ ($s=0$). (b) The colatitude component $B_\theta$ ($s=1$),
with (solid) and without (dashed) the sign $(-1)^s$ of eq.~(\ref{eq:spinsym}) on the second half.
(c) Magnitude of the Fourier coefficients of $B_\theta$ in $\theta$, from 2048 equally spaced samples:
with the sign they vanish to rounding beyond $k=L=185$, so the extended function is a trigonometric
polynomial of degree $L$; without it, the jumps at the poles make them decay only slowly.}
\label{fig:doubled}
\end{figure}

Let $x=\cos\theta$ and $y=\sin\theta$. We compute the colatitude operators with the modified forward
column recursion of \citet{HolmesFeatherstone2002}, which recurses
$Q_l^m=\bar P_l^m(\cos\theta)/\sin^m\theta$, a polynomial of degree $l-m$ in $x$ with the parity of $l-m$,
and obtain $R_l^m=-{\rm d}Q_l^m/{\rm d}x$ from the differentiated recursion.
\citet{HolmesFeatherstone2002} avoid overflow at high orders with one global scale factor and demonstrated
the recursion to degree 2700. We instead scale only the columns whose values would exceed the range of
double precision, each by a power of two, which is removed exactly; potsynth accepts degrees up to 2800
\citep[for higher degrees, see][]{Fukushima2012}. For $m\ge1$ the five operators of
eq.~(\ref{eq:ops}) then follow:
\begin{align}
  \bar P_l^m&=y^m\,Q_l^m,\qquad
  \frac{\bar P_l^m}{\sin\theta}=y^{m-1}\,Q_l^m,\nonumber\\
  \frac{{\rm d}\bar P_l^m}{{\rm d}\theta}&=y^{m-1}\bigl(m\,x\,Q_l^m+y^2R_l^m\bigr),\nonumber\\
  \mathcal A_l^m&=2m(m-1)\,y^{m-2}Q_l^m+y^m\bigl((2m-l(l+1))\,Q_l^m-2x\,R_l^m\bigr),\nonumber\\
  \mathcal B_l^m&=(m-1)\,x\,y^{m-2}Q_l^m+y^m R_l^m.
  \label{eq:opsQR}
\end{align}
The factors $m(m-1)$ and $m-1$ vanish exactly at the orders for which $y^{m-2}$ would be singular, and
$\bar P_l^m/\sin\theta$ and $\mathcal B_l^m$ only occur with $D_c=\partial_\phi$, which removes $m=0$; for
$m=0$ the recursion gives $\bar P_l^0$ and ${\rm d}\bar P_l^0/{\rm d}\theta$ directly. Eq.~(\ref{eq:opsQR})
shows directly that these functions, extended to the torus with the sign of eq.~(\ref{eq:spinsym}), are
smooth across the poles, as the extensions of spin-weighted functions are
\citep{HuffenbergerWandelt2010,McEwenWiaux2011}.

Each operator is thus a sum of terms $y^{m-j}$ times a polynomial in $x$, where $j$ has the parity of
$s_c$, the number of horizontal indices of the functional ($j=0$ for $\bar P_l^m$, 1 for the first
derivatives, 0 or 2 for $\mathcal A_l^m$ and $\mathcal B_l^m$). Kept with its sign on the whole circle
$0\le\theta<2\pi$, $y=\sin\theta$ is, like $x$, a trigonometric polynomial of degree one, so each operator
is a trigonometric polynomial of degree at most $l$ in $\theta$, and the recursion, which involves only
$x$, applies unchanged. The reflection $\theta\to2\pi-\theta$ reverses $y$ and leaves $x$ unchanged, so
$H_{c,i,m}(2\pi-\theta)=(-1)^{m-s_c}H_{c,i,m}(\theta)$; with $e^{im\pi}=(-1)^m$ from $\phi\to\phi+\pi$,
\begin{equation}
  G_{c,i}(2\pi-\theta,\phi+\pi)=(-1)^{s_c}\,G_{c,i}(\theta,\phi),
  \label{eq:spinsym}
\end{equation}
the rule of Section~\ref{sec:overview}. Each $H_{c,i,m}$ is therefore a trigonometric polynomial of degree
at most $L$ on the full period,
\begin{equation}
  H_{c,i,m}(\theta)=\sum_{|k|\le L}\hat H_{c,i,m}[k]\,e^{ik\theta},
  \label{eq:Hhat}
\end{equation}
which gives eq.~(\ref{eq:fourier}) with $\hat G_{c,i}[k,m]=\hat H_{c,i,m}[k]$. Fig.~\ref{fig:doubled}
shows the rule for LCS-1 along a great circle through both poles.

\subsection{Fourier coefficients by FFT}
\label{sec:fft}

The coefficients of eq.~(\ref{eq:Hhat}) follow from samples of $H_{c,i,m}$ at the shifted equispaced
nodes $\theta_j=(j+\frac12)\,2\pi/N_\theta$, $j=0,\ldots,N_\theta-1$:
\begin{equation}
  \hat H_{c,i,m}[k]=\frac{e^{-ik\pi/N_\theta}}{N_\theta}\sum_{j=0}^{N_\theta-1}
  H_{c,i,m}(\theta_j)\,e^{-2\pi ikj/N_\theta},\qquad |k|\le L .
  \label{eq:Hdft}
\end{equation}
For $N_\theta\ge2L+1$ eq.~(\ref{eq:Hdft}) has no aliasing and is exact up to rounding. We take for $N_\theta$ the smallest multiple
of 4, at least $2L+2$, whose only prime factors are 2, 3 and 5, for which FFTs are fastest, for example
$N_\theta=384$ for $L=185$.

For each order $m$, the sums over $l$ in eq.~(\ref{eq:Hm}), weighted by the radial coefficients
$\beta_{p,l,i}$, are formed from the Legendre values of all degrees as soon as the recursion has
computed them for a block of eight nodes, so no table of Legendre values is stored and all
$\rho\,n_c$ angular functions are built in one pass over the orders. The nodes are symmetric under
$\theta\to\pi-\theta$ and $\theta\to2\pi-\theta$, and the shift by half a step and the factor 4 divide them
into four mirror-image quarters with no node on a pole or the equator, so the recursions run on a
quarter of the nodes, one hemisphere of the sphere, with the sums split by the parity of $l-m$, as in
other spherical harmonic transforms \citep[e.g.][]{Schaeffer2013}; the reflection $\theta\to2\pi-\theta$
adds the sign $(-1)^{m-s_c}$.

The cost of this step is that of the recursion, $O(L)$ operations per order and node of the first
quadrant, and of the accumulation, $O(\rho\,n_c)$ per degree, order and node: $O(\rho\,n_cL^3)$ in
all, the set-up cost quoted in Section~\ref{sec:overview}. The FFTs cost
$O(\rho\,n_cM\,N_\theta\log N_\theta)$. Fast algorithms convert spherical harmonic coefficients to Fourier
coefficients in $O(L^2\log^2L)$ operations \citep{Slevinsky2019}, but only after a precomputation for the
given degree that costs $O(L^3\log L)$, more than the direct conversion, or $O(L^3)$ with a thinned
plan. They pay off when one precomputation serves many conversions, and one would serve the $\rho\,n_c$
conversions of a set-up, which are all of the same degree. We nevertheless use the direct computation,
which is simpler and has no approximation beyond rounding (Section~\ref{sec:performance} gives the
set-up times).

\section{Pre-sharpened Grid and Evaluation}
\label{sec:grid}

Steps 3 and 4 of Section~\ref{sec:overview} are the non-uniform FFT on the torus: a grid pre-sharpened by
dividing the Fourier coefficients by the transform of a window, and a window sum at each point
\citep{DuttRokhlin1993,Potts2001,GreengardLee2004,Barnett2019}. What we add is a window width chosen from
the spectrum of the model (one width, the smallest at which every irreducible component meets the
tolerance), a check of that width after the set-up, and one
grid that holds all $\rho\,n_c$ functions, read once per point, with no special case at the poles. We first
recall why pre-sharpening works and how large its error is, then describe the window, the grid and the
evaluation at a point.

\subsection{Window and pre-sharpening}
\label{sec:window}

\begin{figure}
\centering
\includegraphics[width=\figcolwidth]{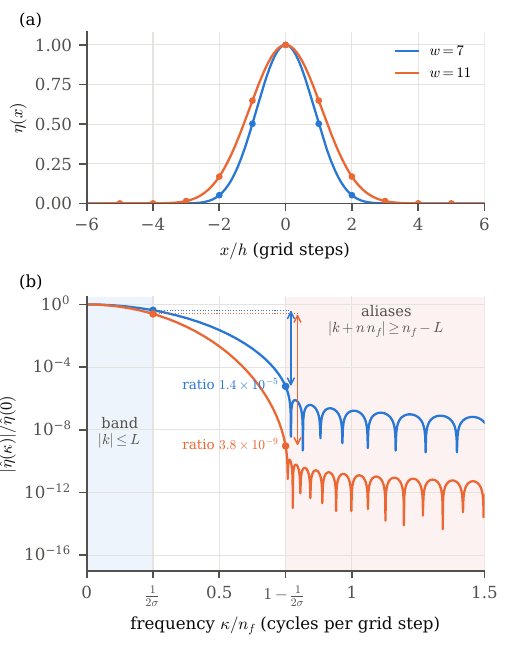}
\caption{(a) The window $\eta$ of eq.~(\ref{eq:es}) at $\sigma=2$, for the widths $w=7$ and $w=11$
used at $\varepsilon=10^{-6}$ and $10^{-10}$; dots mark its values at the grid nodes. (b) Its Fourier
transform, normalized to one at $\kappa=0$, against the frequency $\kappa/n_f=\kappa h/2\pi$ in cycles per grid step. The band $|k|\le L$
reaches to about $1/(2\sigma)$ (blue), and its aliases $k+n\,n_f$ begin at $1-1/(2\sigma)$ (red). The
arrows give the largest aliasing ratio of eq.~(\ref{eq:alias}), $|\hat\eta(n_f-L)/\hat\eta(L)|$, which
applies to the terms at the edge of the band; the measured error, which includes all terms, sets $w$.
Pre-sharpening divides by $\hat\eta(k)$, which stays above 0.2 in the band.}
\label{fig:windowft}
\end{figure}

\begin{figure*}
\centering
\includegraphics[width=\textwidth]{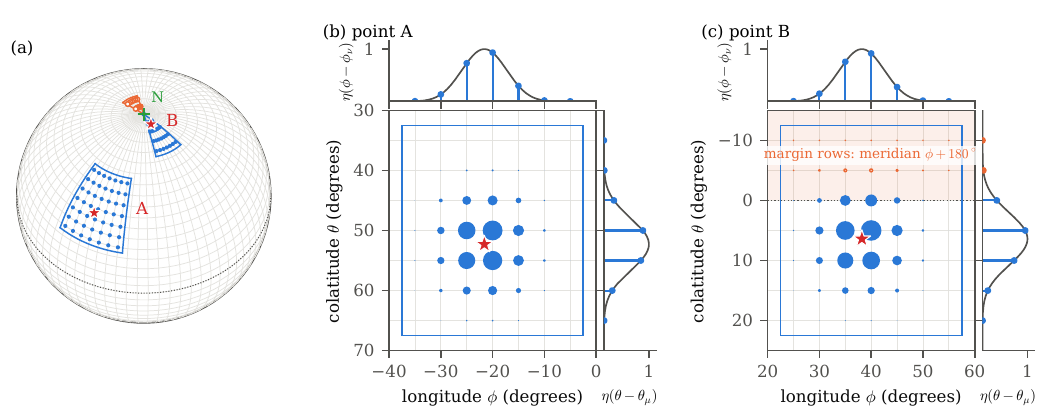}
\caption{Evaluation at a point by the window sum, drawn with a grid spacing $h=5^\circ$ and window width
$w=7$ so that the nodes can be seen; in practice $h=360^\circ/n_f$, e.g.\ $0.48^\circ$ for $L=185$.
(a) The grid lines $\theta_\mu$ and $\phi_\nu$ on the sphere (gray), and the $w\times w$ nodes (dots) of the
windows of two evaluation points (red stars): A at mid-latitude and B near the north pole (green cross). The window of
B reaches past the pole into the margin rows $\theta_\mu<0$, which hold the nodes of the opposite
meridian $\phi+180^\circ$ (orange). (b), (c) The same two windows in the coordinates $(\phi,\theta)$ of
the torus. Each dot is a node, its area the weight $\eta(\theta-\theta_\mu)\,\eta(\phi-\phi_\nu)$ of
eq.~(\ref{eq:windowsum}), the product of the one-dimensional weights on the margins: the nodes nearest the
point carry most of the weight, and those at the edges of the window almost none. The radial
step, which combines the window sums with the $b_i(a/r)$, is not shown.}
\label{fig:window}
\end{figure*}

Consider first one variable, a trigonometric polynomial $f(\theta)=\sum_{|k|\le L}\hat f_k\,e^{ik\theta}$,
and a grid of $n_f$ nodes $\theta_\mu=\mu h$, $h=2\pi/n_f$. Let $\eta$ be a window of width $wh$, with
Fourier transform $\hat\eta(\kappa)=\int\eta(x)\,e^{-i\kappa x}\,{\rm d}x$, and define the pre-sharpened
grid values
\begin{equation}
  \check f[\mu]=\sum_{|k|\le L}\frac{\hat f_k}{\hat\eta(k)}\,e^{ik\theta_\mu}.
  \label{eq:presharp}
\end{equation}
By the Poisson summation formula, $h\sum_\mu\eta(\theta-\theta_\mu)\,e^{ik\theta_\mu}
=\sum_n\hat\eta(k+nn_f)\,e^{i(k+nn_f)\theta}$, summed over all integers $n$, so the window sum reproduces
$f$ up to aliasing terms,
\begin{equation}
  h\sum_\mu\eta(\theta-\theta_\mu)\,\check f[\mu]
  =f(\theta)+\sum_{|k|\le L}\hat f_k\sum_{n\ne0}\frac{\hat\eta(k+nn_f)}{\hat\eta(k)}\,
  e^{i(k+nn_f)\theta}.
  \label{eq:alias}
\end{equation}
Dividing by $\hat\eta(k)$ undoes the smoothing of the window within the band. The error is governed by the
ratios $|\hat\eta(k+nn_f)/\hat\eta(k)|$, with $|k|\le L$ in the band and $|k+nn_f|\ge n_f-L$ outside it. With
the oversampling $n_f\ge\sigma(2L+1)$, $\sigma>1$, these frequencies are separated, and a window whose
transform decays rapidly beyond the band makes the ratios small (Fig.~\ref{fig:windowft}). On the torus the window is the
product $\eta(\theta-\theta_\mu)\,\eta(\phi-\phi_\nu)$, both variables use the same grid spacing $h$, and
eq.~(\ref{eq:alias}) holds in each variable. This gives eq.~(\ref{eq:windowsum}), with the grid values of eq.~(\ref{eq:Gcheck}).

The window is that of eq.~(\ref{eq:es}), with $\zeta=\pi(1-1/(2\sigma))\,w$. This choice ends the rapid
decay of $\hat\eta$ at $\kappa=(1-1/(2\sigma))\,n_f$, where the aliases begin; beyond it $\hat\eta$ only
oscillates at a low level (Fig.~\ref{fig:windowft}b). Its transform has no closed form. We compute $\hat\eta(\kappa)$ for
$\kappa=0,\ldots,L$, and at the alias frequencies for the choice of $w$ below, by Gauss--Legendre
quadrature with $8w+100$ nodes after the substitution $2x/(wh)=\sin t$, which removes the square-root singularity at the ends of the window and makes the integrand an entire function of $t$, so
that the quadrature converges exponentially. The oversampling is $\sigma=2$ by default. The grid size
$n_f$ is the smallest even integer of at least $\sigma(2L+1)$ and $2w$ which, like $N_\theta$
(Section~\ref{sec:fft}), has no prime factors other than 2, 3 and 5: $n_f=750$ for $L=185$ and
$n_f=9000$ for $L=2190$.

\emph{Window width.} The width $w$ starts from a table of the smallest widths whose measured error of the
complete method is below the tolerance $\varepsilon$ for magnetic field models of degrees 13 and 185, on the
250--800~km shell and from $r=a$ to $2a$ (these are the widths of Table~\ref{tab:accuracy}); at $\sigma=2$ it is $w=7$ for $\varepsilon=10^{-6}$ and $w=11$ for
$\varepsilon=10^{-10}$, and at most $w=16$. The power of these fields lies well inside the band, but the ratio of the nearest alias in
eq.~(\ref{eq:alias}), $|\hat\eta(n_f-|k|)/\hat\eta(k)|$, is 60 ($w=7$) to 1100 ($w=11$) times larger at the band edge
$|k|=L$ than at $k=0$ for $L=185$ (Fig.~\ref{fig:windowft}b). An irreducible component with much of its
power at the highest degrees, such as the horizontal gravity gradients near the reference sphere, or a
shell that reaches inside $r=a$, where the highest degrees grow as $u^l$, therefore sees more of the window
error than the table allows for.

For each irreducible component we estimate the root mean square
over the sphere of its window error at nine Chebyshev points across the shell, charging every degree
$l$, in each angle, with twice the largest, over $|k|\le l$, of the summed ratios
$\sum_{n=\pm1,\pm2}|\hat\eta(k+n\,n_f)/\hat\eta(k)|$. For synthetic gravity models to degrees 360 and 720 the largest
measured errors were 0.20 to 0.27 of this estimate, so we widen the window until the estimate, relative to the
largest root mean square of the component in the shell, is below $2\varepsilon$; the largest error of the
window then stays near $\varepsilon/2$, its share of the error budget. For LCS-1 on the Swarm shell and for EGM2008 on the GOCE shell
(Section~\ref{sec:accuracy}) the width of the table is kept; for the synthetic model to degree 360 on a
shell from 21~km inside $r=a$, the window widens by one node at both $\varepsilon=10^{-6}$ and
$10^{-10}$.

\emph{Check after the set-up.} The radial approximation is given half of the error budget and bounded
(eq.~\ref{eq:rankcheck}); the window is given the other half, but its width rests on a root mean square and
a measured factor, not on a bound. This is the choice of Section~\ref{sec:svd} made the other way, for
cost. A bound on the largest window error exists, by the same addition theorem applied to the torus
coefficients of each degree, but it must assume that the aliasing errors of all modes add at one point,
and it widens the window by two or three nodes everywhere, which raises the cost of the window sum by 40
to 100 percent. Instead, after the set-up, the method checks the width it has chosen against the direct summation at
points where the window error is likely to be largest. For each functional it takes the 16 grid nodes where its pre-sharpened grid, combined with
the $b_i$ at the bottom of the shell, has the largest five-point Laplacian, a measure of local
short-wavelength power. Around each of these it places points at the four surrounding cell midpoints,
between the nodes, at the bottom, middle and top of the shell, and it adds 256 points spread uniformly
through the shell. The error of each component is taken relative to its largest magnitude at all these
points. The check does not change the width:
potsynth reports its largest error, and reports a set-up whose check exceeds $\varepsilon$, as it does
for a radial bound above $\tau$ (Appendix~\ref{sec:rhoselect}). For LCS-1 on the Swarm shell
and EGM2008 on the GOCE shell and on Earth's topographic surface (Section~\ref{sec:accuracy}), the check
found errors from $0.09\,\varepsilon$ to $0.82\,\varepsilon$; for EGM2008 on
the GOCE shell at $\varepsilon=10^{-6}$ it found $0.82\,\varepsilon$, against $0.81\,\varepsilon$ measured
at all $1.05\times10^8$ positions. On 12 threads the check takes 14 to 37 percent of the set-up time.

\subsection{Computing and storing the grid}
\label{sec:gridfft}
\label{sec:storage}

The torus is needed to make the colatitude periodic, but the evaluation points have $0\le\theta\le\pi$. A
window centered at such a point reaches only the rows $\theta_\mu$ within $wh/2$ of it, so only the rows from
about $-(w/2+1)h$ to $\pi+(w/2+1)h$ are stored: $n_f/2+w+2$ of the $n_f$ rows. In longitude, $w+\lfloor w/2\rfloor+2$
columns are repeated at the ends of each row, so that a window never wraps around. All $\rho\,n_c$ values
of a node are stored together, padded to a multiple of four for vector arithmetic, so that each of the $w$ rows of a window is
one contiguous block of memory and the window sum forms the $\rho\,n_c$ sums together, in a few passes
over the window when there are more than 48 functions (Section~\ref{sec:eval}).

The stored rows are computed by FFTs in two stages. For each order $m$, the coefficients
$\hat H_{c,i,m}[k]$ of eq.~(\ref{eq:Hdft}) are divided by $\hat\eta(k)\,\hat\eta(m)$, padded with zeros from
$2L+1$ to $n_f$ frequencies, and transformed by an inverse FFT of length $n_f$ to the colatitudes $\theta_\mu$
of the stored rows, where they are written as the longitude coefficients of order $m$. This happens inside
the loop over orders of Section~\ref{sec:fft}, so the Fourier coefficients of an order are used as soon as
they are computed and never stored. When all orders are done, an inverse real FFT of length $n_f$ along
each row gives the values at the nodes $\phi_\nu$, in place. The grid is therefore the only large array of
the set-up, and the FFTs cost $O(\rho\,n_c\,n_f^2\log n_f)=O(\rho\,n_cL^2\log L)$ operations, small next to
the $O(\rho\,n_cL^3)$ of the Legendre sums.

The grid requires about
\begin{equation}
  8\cdot\frac{n_f}{2}\cdot n_f\cdot \rho\,n_c\ \text{bytes}\;\approx\;16\,\sigma^2L^2\,\rho\,n_c\ \text{bytes}
  \label{eq:memory}
\end{equation}
of memory (RAM), with $\rho\,n_c$ padded to a multiple of four. For the field $\mathbf B$ of LCS-1 on the
250--800~km shell at $\varepsilon=10^{-10}$ ($\rho=14$, $n_c=3$), it requires about 100~MiB. For the radial
acceleration $g_r$ alone of EGM2008 on the same shell ($\rho=10$, $n_c=1$), it requires 3.6~GiB, and each
further output functional adds a similar amount. At very high degree, a request for many outputs together
can therefore need more memory than a desktop computer has. The outputs can then be requested in smaller
groups of irreducible components, each with its own set-up and grid, or the points can be split into
colatitude bands, for each of which potsynth stores only the grid rows of the band; both cost time but
not accuracy (Section~\ref{sec:performance}). The grid does not depend on the evaluation points, and once computed it
serves any number of them.

\subsection{Evaluation at a point}
\label{sec:eval}
\label{sec:point}
\label{sec:evalcost}

The set-up provides the grid, the Chebyshev coefficients of the $b_i$ and the window parameters, and each
point is then evaluated on its own. For a point $(r,\theta,\phi)$ in the shell, the window covers the rows
$\mu=\mu_0,\ldots,\mu_0+w-1$ and columns $\nu=\nu_0,\ldots,\nu_0+w-1$, with $\mu_0=\lceil\theta/h-w/2\rceil$
and $\nu_0=\lceil\phi/h-w/2\rceil$ (Fig.~\ref{fig:window}). Three operations follow.
\begin{enumerate}
\item \emph{Window weights.} The $2w$ values $\eta(\theta-\theta_\mu)$ and $\eta(\phi-\phi_\nu)$ come from
eq.~(\ref{eq:es}), at one square root and one exponential each.
\item \emph{Window sum.} The sums $\tilde G_{c,i}(\theta,\phi)$ of eq.~(\ref{eq:windowsum}) are formed for all
$\rho\,n_c$ functions together, in a few passes over the window when there are more than 48 functions. Each of the $w$ rows of the window is one contiguous block of
$w\,\rho\,n_c$ values (Section~\ref{sec:storage}), read in order and accumulated with vector instructions.
\item \emph{Radial combination.} With $t=(a/r-\bar u)/\Delta u$ (eq.~\ref{eq:umap}), the Chebyshev
polynomials $T_k(t)$ follow from their recurrence, four at a time ($T_{k+4}=2T_4T_k-T_{k-4}$), each $b_i(a/r)$ is a short dot product with its stored coefficients, and
$f_c=\sum_{i=1}^{\rho}b_i(a/r)\,\tilde G_{c,i}(\theta,\phi)$. Outputs that are combinations of functionals,
such as $\Gamma_{\theta\theta}$ and $\Gamma_{\phi\phi}$ (Section~\ref{sec:channels}), are formed last.
\end{enumerate}

No step needs special treatment at the poles. A window centered near $\theta=0$ or $\theta=\pi$ reaches
beyond the pole into the margin rows of the grid (Fig.~\ref{fig:window}c), which hold the other half of the torus: the opposite
meridian, with the sign $(-1)^{s_c}$ of eq.~(\ref{eq:spinsym}). The window sum there is the same smooth
interpolation as anywhere else, and the components in the local frame need no rotation or limit.

The window sum dominates the cost: $w^2\rho\,n_c$ multiply-adds, against $2w$ square roots and exponentials
for the weights and about $\rho(n_T+n_c)$ multiply-adds for the radial step, where $n_T$ is the number of
Chebyshev terms of the $b_i$. For the field $\mathbf B$ of LCS-1 on the Swarm shell at
$\varepsilon=10^{-10}$ ($w=11$, $\rho=9$, $\rho\,n_c=27$; Table~\ref{tab:accuracy}), this is about 3300
multiply-adds per point for all three components, against three sums over $34\,595$ coefficients, plus the
Legendre recursions, for direct summation. For one gravity output of EGM2008 on the GOCE shell
($w=11$, $\rho=8$), it is about 1000, against $4.8\times10^6$ coefficients. None of these
counts depends on $L$; the degree enters only through the size of the grid, and so through the memory the
window sum reads (Section~\ref{sec:performance}).

\section{Accuracy}
\label{sec:accuracy}

We test the requirement of eq.~(\ref{eq:requirement}) with two models at the positions of the measurement
samples of two different satellite missions. The first is the lithospheric field model LCS-1 ($L=185$) at the 1~Hz positions of the Swarm
satellites A, B and C from 25 November 2013 to 6 November 2026, in all $1.22\times10^9$ positions at
altitudes from 409 to 531~km (altitudes in this paper are above the sphere of radius 6371.2~km). The second is the gravity field model EGM2008 ($L=2190$, tide-free, the full
potential including the degree-0 term, with no normal field removed) at the 1~Hz positions of GOCE from its gravity gradient
products (EGG\_TRF\_2), from 1 November 2009 to 19 October 2013, in all $1.05\times10^8$ positions at
altitudes from 220 to 281~km. In each case the positions also set the shell. For LCS-1 we evaluate the
field $\mathbf B$ ($n_c=3$), with the radial and horizontal irreducible components, and $\mathbf B$ with
its gradient tensor $\nabla\mathbf B$ ($n_c=8$), which adds the radial--radial, radial--horizontal and shear
components; for EGM2008 we evaluate $\mathbf g$ and $\mathbf g$ with $\boldsymbol\Gamma$, whose irreducible
components are those of $\mathbf B$ and of $\mathbf B$ with $\nabla\mathbf B$. The reference is the direct summation of the same software in double
precision (Section~\ref{sec:performance}) and, at a subset of the test points, an independent direct summation in quadruple precision (113-bit
significand), with its own Legendre recursion and its own
formulas for the tensor in the local frame, from the same coefficients rounded to double precision.
It agrees with the extended-precision reference values of the potsynth test suite to within
$10^{-16}$ of their largest magnitude, and on the Swarm shell with the same code in 80-bit arithmetic
to $4\times10^{-18}$. For each irreducible component $q$ we report
\begin{equation}
  e_q=\frac{\max_j\bigl|\tilde f_q(\mathbf r_j)-f_q(\mathbf r_j)\bigr|}{\max_j\bigl|f_q(\mathbf r_j)\bigr|},
  \label{eq:measerr}
\end{equation}
the maximum over the test points $\mathbf r_j$ of the left side of eq.~(\ref{eq:requirement}), divided by
the largest magnitude of $q$ at those points in place of its maximum over the shell. We report four tests: a
sweep of tolerances at a sample of Swarm positions (Table~\ref{tab:accuracy}), all positions of both
missions (Table~\ref{tab:perf}), Earth's topographic surface (Table~\ref{tab:surface}), and points chosen
where the error should be largest, including the poles (Table~\ref{tab:worstcase}).

\begin{table*}
\caption{Accuracy and cost against the tolerance $\varepsilon$ for LCS-1 ($L=185$) at $10^7$ Swarm
positions (altitudes 409--531~km): number of radial functions $\rho$, window width $w$, grid size,
evaluation time per point on 12 threads, and the largest error $e_q/\varepsilon$
(eq.~\ref{eq:measerr}) over the irreducible components, with the direct summation as reference. At
$\varepsilon=10^{-14}$ potsynth reports that the tolerance is not reached, and the errors include
that of the double-precision reference, up to $1.2\times10^{-14}$; against a quadruple-precision
reference (column Q of Table~\ref{tab:worstcase}) the error of the method at this tolerance is
$1.00\,\varepsilon$. The
positions are spread over the whole mission and so are sparse in the grid, which makes the times per
point longer than for the complete data set (Table~\ref{tab:perf}).}
\label{tab:accuracy}
\begin{tabular}{@{}l@{\qquad}rrrrr@{\qquad}rrrrr@{}}
\hline
 & \multicolumn{5}{c}{$\mathbf B$ ($n_c=3$)} & \multicolumn{5}{c}{$\mathbf B$, $\nabla\mathbf B$ ($n_c=8$)}\\
$\varepsilon$ & $\rho$ & $w$ & grid (MiB) & time (ns) & $\max e_q/\varepsilon$ & $\rho$ & $w$ & grid (MiB) & time (ns) & $\max e_q/\varepsilon$\\
\hline
$10^{-3}$ & 5 & 4 & 35 & 64 & 0.63 & 5 & 4 & 88 & 138 & 0.65\\
$10^{-4}$ & 5 & 5 & 35 & 66 & 0.38 & 6 & 5 & 106 & 139 & 0.52\\
$10^{-5}$ & 6 & 6 & 44 & 75 & 0.51 & 6 & 6 & 107 & 151 & 0.51\\
$10^{-6}$ & 7 & 7 & 54 & 79 & 0.51 & 7 & 7 & 125 & 185 & 0.51\\
$10^{-7}$ & 7 & 8 & 54 & 93 & 0.35 & 8 & 8 & 144 & 192 & 0.42\\
$10^{-8}$ & 8 & 9 & 54 & 95 & 0.42 & 8 & 9 & 144 & 209 & 0.42\\
$10^{-9}$ & 8 & 10 & 54 & 101 & 0.42 & 9 & 10 & 163 & 226 & 0.42\\
$10^{-10}$ & 9 & 11 & 64 & 126 & 0.32 & 9 & 11 & 164 & 250 & 0.36\\
$10^{-11}$ & 10 & 12 & 73 & 154 & 0.29 & 10 & 12 & 183 & 294 & 0.29\\
$10^{-12}$ & 10 & 13 & 73 & 150 & 0.30 & 11 & 13 & 202 & 326 & 0.30\\
$10^{-13}$ & 11 & 14 & 83 & 172 & 0.25 & 11 & 14 & 203 & 365 & 0.29\\
$10^{-14}$ & 12 & 15 & 83 & 186 & 1.81 & 12 & 15 & 222 & 423 & 1.79\\
\hline
\end{tabular}
\end{table*}

\emph{Tolerance sweep.} Table~\ref{tab:accuracy} gives the largest $e_q/\varepsilon$ over the irreducible components for LCS-1
at $10^7$ Swarm positions spread evenly over the whole data set, for tolerances from $10^{-3}$ to
$10^{-14}$. From $\varepsilon=10^{-3}$ to $10^{-13}$, every irreducible component of both requests meets
the tolerance, with largest errors between $0.25\,\varepsilon$ and $0.65\,\varepsilon$. The error follows the
tolerance over ten orders of magnitude without falling far below it, which shows that the choices of
$\rho$ and $w$ do not spend effort on accuracy that was not asked for. The window width grows by one node
per decade, $w=1-\log_{10}\varepsilon$, and the number of radial functions grows more slowly. At
$\varepsilon=10^{-14}$ the errors reach $1.8\,\varepsilon$, and potsynth reports for both requests that
the bound of the radial step, $1.5\times10^{-14}$ for $\mathbf B$ and $1.7\times10^{-14}$ with
$\nabla\mathbf B$, is above its tolerance $\varepsilon/2$, so that the set-up supports tolerances from
$3.0\times10^{-14}$ and $3.5\times10^{-14}$, respectively. This is also the level of rounding in double precision, which the reference shares. To separate the
two, we evaluated both requests at $10^5$ points of the Swarm shell and at the points near the poles of
column P against the direct summation in quadruple precision (column Q of Table~\ref{tab:worstcase}). At these points the errors against the
direct summation in double precision are $1.46\,\varepsilon$ for $\mathbf B$ and $1.91\,\varepsilon$
with $\nabla\mathbf B$, close to those of Table~\ref{tab:accuracy}, but against the quadruple-precision
reference they are $1.00\,\varepsilon$ for both. The direct summation in double precision
is itself in error by up to $1.2\times10^{-14}$ of the largest magnitude of each irreducible component,
largest within $6^\circ$ of the poles. Most of the excess in Table~\ref{tab:accuracy} therefore belongs to
the reference, and the method reaches about $\varepsilon$ at this tolerance, in keeping with the bound
that potsynth reports. We claim that the method meets the requirement of eq.~(\ref{eq:requirement}) on satellite
shells for $\varepsilon\ge10^{-13}$.

\begin{table*}
\caption{Computing time for LCS-1 ($L=185$) at all $1.22\times10^9$ positions of Swarm A, B and C (25 November 2013 to 6 November 2026, altitudes 409--531~km), and for EGM2008 ($L=2190$) at all
$1.05\times10^8$ positions of GOCE (1 November 2009 to 19 October 2013, altitudes 220--281~km), with 12
threads on two six-core Intel Xeon E5-2620 v3 processors (12 cores, 24 hardware threads): number of
radial functions $\rho$, window width $w$, grid size, set-up time, evaluation time per point of the fast
method and of the direct summation, the ratio of the total times of the direct summation and of the fast
method including its set-up, and the largest error $e_q/\varepsilon$ (eq.~\ref{eq:measerr}) over the
irreducible components. Both methods were run on every position.}
\label{tab:perf}
\begin{tabular}{@{}lllrrrrrrrr@{}}
\hline
Model & Request & $\varepsilon$ & $\rho$ & $w$ & grid (MiB) & set-up (s) & fast (ns) & direct ($\mu$s) & speed-up & $\max e_q/\varepsilon$\\
\hline
LCS-1 & $\mathbf B$ ($n_c=3$) & $10^{-6}$ & 7 & 7 & 54 & 0.06 & 55 & 2.18 & 40 & 0.54\\
 &  & $10^{-10}$ & 9 & 11 & 64 & 0.06 & 89 & 2.18 & 25 & 0.35\\
 & $\mathbf B$, $\nabla\mathbf B$ ($n_c=8$) & $10^{-6}$ & 7 & 7 & 125 & 0.11 & 100 & 7.39 & 74 & 0.54\\
 &  & $10^{-10}$ & 9 & 11 & 164 & 0.16 & 179 & 7.39 & 41 & 0.43\\[3pt]
EGM2008 & $\mathbf g$ ($n_c=3$) & $10^{-6}$ & 5 & 7 & 4960 & 6.3 & 63 & 334 & 2708 & 0.81\\
 &  & $10^{-10}$ & 8 & 11 & 7452 & 8.9 & 107 & 334 & 1743 & 0.17\\
 & $\mathbf g$, $\boldsymbol\Gamma$ ($n_c=8$) & $10^{-6}$ & 6 & 7 & 14881 & 23.3 & 133 & 1134 & 3186 & 0.81\\
 &  & $10^{-10}$ & 9 & 11 & 22356 & 33.2 & 379 & 1134 & 1630 & 0.17\\
\hline
\end{tabular}
\end{table*}

\emph{All mission positions.} On all positions of both missions, at $\varepsilon=10^{-6}$ and $10^{-10}$ (Table~\ref{tab:perf}), every
irreducible component meets the tolerance. For LCS-1 the errors are between $0.28\,\varepsilon$ and
$0.54\,\varepsilon$, so the sample of $10^7$ positions in Table~\ref{tab:accuracy} is representative. For
EGM2008 they are between $0.73\,\varepsilon$ and $0.81\,\varepsilon$ at $\varepsilon=10^{-6}$, where the
error of the window dominates and is common to all components, and $0.17\,\varepsilon$ for every component
at $10^{-10}$. At $\varepsilon=10^{-6}$ the margin below $\varepsilon$ is therefore smaller for the high-degree
gravity model than for the lithospheric field, but the requirement is met for all $1.05\times10^8$
positions and all five irreducible components of $\mathbf g$ and $\boldsymbol\Gamma$.

\emph{Shear of $\boldsymbol\Gamma$.} The method computes $\Gamma_{\theta\theta}-\Gamma_{\phi\phi}$ as one
of its five combinations, and potsynth returns this horizontal shear as an output of its own. At the
smallest tolerances it should be used in place of the difference of the outputs $\Gamma_{\theta\theta}$
and $\Gamma_{\phi\phi}$. On the GOCE shell each of these is about 300 times larger than the shear, so
rounding them to double precision alone leaves an error of about $4\times10^{-14}$ of the largest shear in
their difference, almost half of $\varepsilon$ at $10^{-13}$ and more than $\varepsilon$ at $10^{-14}$,
whatever the method that computed them. Against the quadruple-precision reference, the shear formed as
this difference is in error by $5.5\times10^{-14}$ at $\varepsilon=10^{-13}$ and $4.5\times10^{-14}$ at
$10^{-14}$, and by $5.2\times10^{-14}$ when $\Gamma_{\theta\theta}$ and $\Gamma_{\phi\phi}$ come from the
direct summation in double precision. The shear returned directly is in error by $1.9\times10^{-14}$ at
$\varepsilon=10^{-13}$ and $9.3\times10^{-15}$ at $10^{-14}$, within the tolerance at both, and its direct
summation in double precision by $1.4\times10^{-14}$.

\emph{Earth's topographic surface.} Gravity models are also evaluated on Earth's surface, which lies
inside $r=a$ over most of the globe (Section~\ref{sec:potential}). We evaluated EGM2008 at $10^5$ points
drawn uniformly in area over the surface of the ETOPO 2022 relief model at 1 arc-minute \citep{ETOPO2022}, with
the heights, which ETOPO 2022 gives above the EGM2008 geoid, added to the WGS84 ellipsoid, and the sea
surface over the oceans; the geoid height, at most about 110~m, is neglected, which does not matter for
this test. The surface points lie between 6356.8 and 6382.5~km from the center, and 96 percent of
them have $u>1$. We also evaluated EGM2008 at $10^5$ points spread uniformly through the shell from 6356.3 to
6387.0~km, which contains the whole surface, and used this shell for the method. Since $u$ exceeds 1 over most of this shell, the highest degrees, which on the 250--800~km
shell fall below the rounding level within its lower half (Fig.~\ref{fig:radialbasis}a), contribute
everywhere in it, and the method uses 10 to 14 radial functions (Table~\ref{tab:surface}). Every irreducible component meets the tolerance, with errors of at most $0.15\,\varepsilon$.
We also evaluated both requests at tighter tolerances on the same points. At $\varepsilon=10^{-12}$ the method
uses 16 radial functions and $w=14$, and every irreducible component meets the tolerance, with errors of at
most $0.39\,\varepsilon$ for $\mathbf g$ and $0.76\,\varepsilon$ for $\mathbf g$ with $\boldsymbol\Gamma$.
For $\mathbf g$ with $\boldsymbol\Gamma$, potsynth reports that the bound of the radial step,
$5.5\times10^{-13}$, is 10 percent above its tolerance $\varepsilon/2$, although the measured errors meet
$\varepsilon$. At $10^{-13}$ the errors reach $3.8\,\varepsilon$ for $\mathbf g$ and $7.7\,\varepsilon$ for
$\boldsymbol\Gamma$, since the rounding floor of the bound on this shell is about $5\times10^{-13}$
(Section~\ref{sec:svd}), and potsynth reports both set-ups. The floor lies higher here than on satellite
shells because the highest degrees, multiplied by $u^{l}$ with $u>1$, are about 1800 times larger at the
inner radius of the shell than at $r=a$, and so are the rounding errors of the radial functions which represent them.
The direct summation in double precision is itself in error by up to $4.5\times10^{-13}$ in this
shell, but against the quadruple-precision reference the errors of the method at points in the shell
are at most $0.64\,\varepsilon$ at $10^{-12}$ and $5.24\,\varepsilon$ at $10^{-13}$
(Table~\ref{tab:worstcase}), so the excess at $10^{-13}$ belongs to the method.
We therefore claim that the method meets the requirement of eq.~(\ref{eq:requirement}) on the
topographic surface for $\varepsilon\ge10^{-12}$.

\emph{Root mean square only.} When only the
root mean square over the sphere is constrained (Section~\ref{sec:svd}), the errors on the surface reach
$5.1\,\varepsilon$ for $\mathbf g_h$ at $\varepsilon=10^{-6}$ and $52\,\varepsilon$ for the
radial--horizontal component of $\boldsymbol\Gamma$ at $10^{-10}$, while uniformly drawn
points all meet the tolerance. The points that fail lie where two conditions coincide: the short-wavelength part of
the field is strong, as it is over rugged mountains, and the radius is near the end of the shell, where the
residual of the radial approximation peaks (Appendix~\ref{sec:rhoselect}). High mountains at low latitudes, such
as the Andes, meet both, because the ellipsoid is farthest from the center near the equator and the
mountains add several kilometers to it; they are the highest points of the surface, near the top of the
shell. Uniformly drawn points rarely fall in such places, which fill a small fraction of its volume.
A test of the maximum error therefore needs points where the model is used, and not only points spread at
random.

\begin{table}
\caption{EGM2008 ($L=2190$) on Earth's topographic surface: largest error $e_q/\varepsilon$
(eq.~\ref{eq:measerr}) over the irreducible components at $10^5$ points on the ETOPO 2022 surface and at
$10^5$ points spread uniformly through the shell from 6356.3 to 6387.0~km that contains it, with the number of radial
functions $\rho$, the window width $w$ and the grid size.}
\label{tab:surface}
\begin{tabular}{@{}llrrrrr@{}}
\hline
Request & $\varepsilon$ & $\rho$ & $w$ & grid (GiB) & surface & shell\\
\hline
$\mathbf g$ & $10^{-6}$ & 10 & 8 & 9.7 & 0.02 & 0.09\\
 & $10^{-10}$ & 14 & 12 & 13.3 & 0.05 & 0.13\\
$\mathbf g$, $\boldsymbol\Gamma$ & $10^{-6}$ & 10 & 8 & 24.2 & 0.07 & 0.13\\
 & $10^{-10}$ & 13 & 12 & 31.5 & 0.09 & 0.15\\
\hline
\end{tabular}
\end{table}

\emph{Worst-case points.} The positions of a mission need not include the places where the error of the method is largest, so
we also evaluated both models at four sets of test points in each shell (Table~\ref{tab:worstcase}):
points drawn uniformly from the shell (S1); points midway between the nodes of the grid in both angles,
$\theta=(\mu+\frac12)h$ and $\phi=(\nu+\frac12)h$ (S2); points at 65 radii clustered at the ends of the shell, the 33 Chebyshev--Lobatto points
$\cos(\pi j/32)$ mapped onto the shell and the midpoints between them, where the radial error peaks
(S3); and, for EGM2008, the 1000 positions where the horizontal shear of $\boldsymbol\Gamma$ is
largest at the bottom of the shell, at the same radii (S4). The errors are relative to the largest
magnitude of each irreducible component at $10^6$ uniformly drawn points, an estimate of its
maximum over the shell in eq.~(\ref{eq:requirement}). In the Swarm and GOCE shells every irreducible
component meets the tolerance at every set of points and every tolerance from $10^{-3}$ (LCS-1) or
$10^{-6}$ (EGM2008) down to $10^{-13}$, with errors of at most $0.69\,\varepsilon$ for LCS-1 and
$0.87\,\varepsilon$ for EGM2008; the points between the grid nodes and the strong-field points give
errors close to or below those of S1. In the shell from 6356.3 to 6387.0~km that
contains the topographic surface, every irreducible component meets the tolerance from $10^{-6}$ to
$10^{-12}$, with errors of at most $0.78\,\varepsilon$, at the strong-field points at $10^{-12}$, about
twice those of S1. At $10^{-13}$ the errors at the sets S1 to S4 reach 2.9 to
$8.0\,\varepsilon$, and for every set of points the worst point of each component that misses the
tolerance lies at the bottom of the shell at low latitudes, under the Andes and New Guinea, where the
short-wavelength part of the field is strongest. The quadruple-precision reference gives the same picture
(column Q), so these tests support the claims made above: $\varepsilon\ge10^{-13}$ on
satellite shells and $\varepsilon\ge10^{-12}$ on the topographic surface.

\emph{Poles.} Neither mission reaches the poles: the Swarm orbits come no closer than about $2^\circ$, and
the sun-synchronous orbit of GOCE no closer than about $6.7^\circ$. We therefore evaluated both models at
$\theta=0$ and $\pi$, at $\theta=10^{-k}$ and
$\pi-10^{-k}$ for $k=1,\ldots,15$, and at $10^3$ random colatitudes within one grid step $h$ of each
pole, each at 64 longitudes and at the bottom, middle and top of the shell (column P of
Table~\ref{tab:worstcase}). Every output is finite, and the horizontal and tensor components at the
poles refer to the frame defined by the longitude of the point, as in both direct summations. At every
tolerance claimed, the errors at these points are of the same size as elsewhere in the shell, and below
$\varepsilon$: against the
direct summation in double precision at most $0.54\,\varepsilon$ for LCS-1, $0.81\,\varepsilon$ for
EGM2008 in the GOCE shell and $0.06\,\varepsilon$ in the surface shell, and at $\theta=0$ and $\pi$
exactly at most $0.48\,\varepsilon$, $0.74\,\varepsilon$ and $0.06\,\varepsilon$ against the
quadruple-precision reference. This supports the statement of Section~\ref{sec:point} that no step
needs special treatment at the poles. Near the poles the direct summation in double precision is less
accurate than elsewhere: for LCS-1 it is in error by up to $1.2\times10^{-14}$ at $\theta=0.1$, against
at most $2.4\times10^{-15}$ at the poles themselves.

\begin{table*}
\caption{Accuracy at worst-case points: the largest error $e_q/\varepsilon$ over the irreducible
components, relative to the largest magnitude of each at $10^6$ points drawn uniformly from the shell
(eq.~\ref{eq:requirement}). S1: uniformly drawn points ($10^7$ for Swarm, $10^6$ otherwise).
S2: $10^6$ points midway between the grid nodes of each request and tolerance. S3: $10^4$ points at
each of 65 radii clustered at the ends of the shell. S4: the 1000 positions of largest horizontal
shear of $\boldsymbol\Gamma$ at the bottom of the shell, at the same radii. P: 390\,144 points at and
near the poles. S1 to P are against the direct summation in double precision; Q is against a direct
summation in quadruple precision, at $10^5$ (LCS-1) or $2\times10^4$ (EGM2008) points drawn from S1 to
S4 and all the points of P. Values above 1 are in bold. The surface shell is the shell from 6356.3 to
6387.0~km of Table~\ref{tab:surface}.}
\label{tab:worstcase}
\begin{tabular}{@{}lllrrrrrr@{}}
\hline
Model, shell & Request & $\varepsilon$ & S1 & S2 & S3 & S4 & P & Q\\
\hline
LCS-1, Swarm & $\mathbf B$ & $10^{-3}$ & 0.59 & 0.67 & 0.58 & -- & 0.47 & 0.62\\
 &  & $10^{-6}$ & 0.48 & 0.57 & 0.44 & -- & 0.43 & 0.56\\
 &  & $10^{-10}$ & 0.32 & 0.07 & 0.33 & -- & 0.21 & 0.24\\
 &  & $10^{-12}$ & 0.28 & 0.35 & 0.23 & -- & 0.24 & 0.33\\
 &  & $10^{-13}$ & 0.24 & 0.19 & 0.22 & -- & 0.28 & 0.21\\
 &  & $10^{-14}$ & \textbf{1.12} & \textbf{1.51} & 0.85 & -- & \textbf{1.24} & 1.00\\
 & $\mathbf B$, $\nabla\mathbf B$ & $10^{-3}$ & 0.62 & 0.69 & 0.59 & -- & 0.54 & 0.65\\
 &  & $10^{-6}$ & 0.48 & 0.57 & 0.44 & -- & 0.43 & 0.56\\
 &  & $10^{-10}$ & 0.37 & 0.09 & 0.36 & -- & 0.21 & 0.27\\
 &  & $10^{-12}$ & 0.28 & 0.35 & 0.23 & -- & 0.24 & 0.33\\
 &  & $10^{-13}$ & 0.27 & 0.19 & 0.27 & -- & 0.28 & 0.22\\
 &  & $10^{-14}$ & \textbf{1.12} & \textbf{1.58} & 1.00 & -- & \textbf{1.91} & \textbf{1.00}\\[4pt]
EGM2008, GOCE & $\mathbf g$ & $10^{-6}$ & 0.79 & 0.85 & 0.79 & 0.85 & 0.81 & 0.85\\
 &  & $10^{-10}$ & 0.17 & 0.07 & 0.17 & 0.06 & 0.08 & 0.17\\
 &  & $10^{-12}$ & 0.54 & 0.59 & 0.54 & 0.58 & 0.56 & 0.58\\
 &  & $10^{-13}$ & 0.20 & 0.17 & 0.19 & 0.24 & 0.21 & 0.20\\
 &  & $10^{-14}$ & \textbf{1.47} & \textbf{1.47} & \textbf{1.49} & \textbf{1.31} & \textbf{1.08} & 0.97\\
 & $\mathbf g$, $\boldsymbol\Gamma$ & $10^{-6}$ & 0.79 & 0.85 & 0.79 & 0.87 & 0.81 & 0.87\\
 &  & $10^{-10}$ & 0.17 & 0.07 & 0.17 & 0.06 & 0.08 & 0.17\\
 &  & $10^{-12}$ & 0.54 & 0.59 & 0.54 & 0.63 & 0.55 & 0.61\\
 &  & $10^{-13}$ & 0.78 & 0.78 & 0.78 & 0.78 & 0.78 & 0.55\\
 &  & $10^{-14}$ & \textbf{7.78} & \textbf{7.78} & \textbf{7.77} & \textbf{7.77} & \textbf{7.77} & \textbf{4.54}\\[4pt]
EGM2008, surface shell & $\mathbf g$ & $10^{-6}$ & 0.17 & 0.15 & 0.15 & 0.20 & 0.03 & 0.18\\
 &  & $10^{-10}$ & 0.13 & 0.24 & 0.19 & 0.24 & 0.05 & 0.20\\
 &  & $10^{-12}$ & 0.36 & 0.35 & 0.30 & 0.78 & 0.02 & 0.64\\
 &  & $10^{-13}$ & \textbf{3.87} & \textbf{2.92} & \textbf{3.60} & \textbf{7.98} & 0.14 & \textbf{5.24}\\
 &  & $10^{-14}$ & \textbf{39} & \textbf{23} & \textbf{37} & \textbf{79} & \textbf{1.19} & \textbf{53}\\
 & $\mathbf g$, $\boldsymbol\Gamma$ & $10^{-6}$ & 0.17 & 0.15 & 0.15 & 0.20 & 0.03 & 0.18\\
 &  & $10^{-10}$ & 0.13 & 0.19 & 0.19 & 0.24 & 0.06 & 0.20\\
 &  & $10^{-12}$ & 0.37 & 0.40 & 0.31 & 0.78 & 0.03 & 0.64\\
 &  & $10^{-13}$ & \textbf{3.87} & \textbf{3.85} & \textbf{3.78} & \textbf{7.96} & 0.17 & \textbf{5.24}\\
 &  & $10^{-14}$ & \textbf{39} & \textbf{41} & \textbf{38} & \textbf{79} & \textbf{1.32} & \textbf{53}\\
\hline
\end{tabular}
\end{table*}

\section{Performance}
\label{sec:performance}

All timings were made on two six-core Intel Xeon E5-2620 v3 processors (2.4~GHz; 12 cores and, with
hyper-threading, 24 hardware threads), using 12 threads, with potsynth compiled by GCC 13.3 with
its default options (\texttt{-O3 -march=native -ffp-contract=fast -fno-math-errno}) and OpenMP, and its FFTs computed by pocketfft \citep{pocketfft}. We bound the memory of every run to the first processor and
pinned the threads, one per core up to 12 threads. Left to the operating system, the time of the fast
method varied from run to run by tens of percent, with the split of the grid between the memories of the
two processors (EGM2008) and with the placement of the threads (LCS-1). The reference is the direct summation of potsynth, which runs the
Legendre recursions for blocks of points, vectorized across the points of a block, accumulates all
requested functionals in one pass over the degrees, and is parallelized over the points on the same
threads. Reading the model coefficients and the positions from files is done before the timed calls
and is not included in the times. The set-up time covers the radial basis, the computation of the grid in
memory and the check of the window against direct summation (Section~\ref{sec:window}), and is the best
of three runs; the evaluation time covers the calls that evaluate the points, and is also the best of three
runs.

We compare with direct summation because it remains the method in general use for evaluating models at
scattered points, in geomagnetism and geodesy alike \citep[e.g.][]{HolmesFeatherstone2002,FantinoCasotto2009,Du2015},
and because it is exact to rounding, so that it also serves as the reference for the errors. The NUFFT-based
methods of Section~\ref{sec:bg-nufft} evaluate on a single sphere, and the gradient approach needs many terms
for a thick shell at high degree (Section~\ref{sec:taylor}); the closest method for points scattered in a
shell is that of \citet{Ivanov2018}, with which we compare potsynth at the end of this section.

Table~\ref{tab:perf} gives the times for both models, with both methods run on every position. For
LCS-1, including the set-up, the fast method is 25 to 74 times faster than the direct summation. Adding the
gradient tensor multiplies the time per point of the direct summation by 3.4 but that of the fast method by
only 1.8 to 2.0, because all functionals share one window sum and one set of radial functions. For EGM2008
the same holds at $\varepsilon=10^{-6}$ (2.1), but at $10^{-10}$ a point of the fast method takes 3.5 times
as long, since its window sum then reads about 70~kB, against 19~kB at $10^{-6}$, from a grid of 22~GiB,
and reading the memory limits it.

For EGM2008, direct summation of the $1.05\times10^8$ GOCE positions takes 9.7~h for $\mathbf g$ and
32.9~h for $\mathbf g$ with $\boldsymbol\Gamma$. The fast method takes between 13 and 73~s including the
set-up, which makes it 1600 to 3200 times faster. The speed-up grows with
the degree because the direct summation costs $O(L^2)$ operations per point while the window sum does not
depend on $L$. At this degree the set-up takes 6.3 to 33~s, between 44 and 63 percent of the total time
of the fast method, and the grid requires 4.8 to 21.8~GiB of memory. Where that exceeds the memory of the
computer, the irreducible components can be requested in smaller groups, or the points split into
colatitude bands (Section~\ref{sec:storage}); the
speed-up of each group is then to be compared with the direct summation of the same group, which is also
cheaper.

Table~\ref{tab:groups} gives each irreducible component of $\mathbf g$ and $\boldsymbol\Gamma$ requested
on its own ($\Gamma_{rr}$ and $(\Gamma_{r\theta},\Gamma_{r\phi})$ through the generic interface of potsynth), with both methods, at all GOCE positions and at $10^8$ random points throughout the shell that
contains the topographic surface, with the memory of each run capped at 8 or 16~GiB. These runs were made
separately, on one node of the Fir cluster of the Digital Research Alliance of Canada, with two 96-core
AMD EPYC 9655 processors in eight memory domains of 24 cores, and with potsynth compiled in the same way
(GCC 12.3). Up to eight runs shared the node, each on its own memory domain, with its memory bound there,
8 threads pinned one per core, and its memory capped by the job scheduler. Each run passed the points to
potsynth in calls of $10^7$ points. Their set-up times are the best of
three, as in Table~\ref{tab:perf}, but their evaluation times are from a single pass over the points, the
direct summation was timed at $10^6$ of the points and scaled to all of them, and the times are not comparable with those of
Tables~\ref{tab:perf} and \ref{tab:threads}. Every component stayed within the tolerance, with errors of
at most $0.79\,\varepsilon$. Each group has its own radial basis, with fewer functions than the full
request where it has fewer outputs ($\rho=6$ for $g_r$ at $10^{-10}$ on the GOCE shell, against 8 for
$\mathbf g$). The grid accounts for nearly all the
memory: the peak of a run exceeds its grid by up to about 0.7~GiB, of which 0.3 to 0.5~GiB are the points and
outputs of a call and the arrays with which potsynth sorts them. With calls of $10^6$ points the peaks are
up to 0.3~GiB lower, but the evaluation takes up to 3.6 times longer, since potsynth sorts the points of each
call, in chunks of up to one point per 256 bytes of grid, by their place on the grid, and a larger call lets more points share each part of the grid that is
read from memory. We count a run as fitting a computer with 8~GB if its peak is at most 6.5~GiB, which
leaves room for the operating system; under the 8~GiB cap of the job scheduler, every run whose grid
was smaller than the cap completed.

On the GOCE shell the largest group needs 4.2~GiB at $10^{-6}$, and the five groups take 17~s together,
against about 24~h for the direct summation of the same groups at its measured rate. At $10^{-10}$ the largest groups need 6.7~GiB,
and the five groups take 25~s. With calls of $10^6$ points no group needs more than 6.45~GiB, so all of
$\mathbf g$ and $\boldsymbol\Gamma$ can also be evaluated on a computer with 8~GB at this tolerance, in
43~s. Including the set-up, each group is 2900 to 6700 times faster than the direct summation of the
same group.

The shell of the topographic surface needs more radial functions (Section~\ref{sec:accuracy}), 8 to 14
per group, and so more memory. At $10^{-6}$ three groups need 6.6~GiB, while $\mathbf g$ requested whole
needs 10.3~GiB; the five groups take 24~s for $10^8$ points, against about 23~h for direct summation, and with
calls of $10^6$ points every group fits a computer with 8~GB (at most 6.4~GiB), where the five groups take
55~s. At $10^{-10}$, $g_r$ and $\Gamma_{rr}$ fit (4.1 and 5.3~GiB), but $\mathbf g_h$,
$(\Gamma_{r\theta},\Gamma_{r\phi})$ and the horizontal shear need 9.0 to 9.1~GiB and were stopped at the
8~GiB cap. An irreducible component is the
smallest group of outputs that can be requested, so at this tolerance on this shell the groups need a
computer with 16~GB, where the five groups take 37~s, against 23~h. To stay within 8~GB, the points
would have to be split into colatitude bands, each with its own set-up and a grid of only its rows
(Section~\ref{sec:storage}), at the cost of a set-up per band. Each group is 1900
to 4400 times faster than its direct summation on this shell.

\begin{table*}
\caption{Each irreducible component of $\mathbf g$ and $\boldsymbol\Gamma$ of EGM2008 ($L=2190$) requested
on its own, at all $1.05\times10^8$ GOCE positions and at $10^8$ random points throughout the shell from 6356.3 to
6387.0~km that contains the topographic surface (Table~\ref{tab:surface}), on one memory domain of a node of
the Fir cluster (AMD EPYC 9655) with 8 threads: number of outputs $n_c$, number of radial functions $\rho$,
window width $w$, peak memory of the run, set-up time (best of three), time per point of the fast method and
of the direct summation of the same group, the latter measured at $10^6$ points evenly spaced through the
set, speed-up including the set-up for all the points, and the largest error $e_q/\varepsilon$ against the
direct summation at those $10^6$ points. The points
are passed to potsynth in calls of $10^7$ points. Peaks in bold exceed 6.5~GiB, the most a computer with
8~GB leaves to one program; those of 9.0~GiB or more exceed the 8~GiB cap of the job scheduler, under which
these runs were stopped. The times are not comparable with those of Tables~\ref{tab:perf} and
\ref{tab:threads}.}
\label{tab:groups}
\begin{tabular}{@{}lrrrrrrrrrr@{}}
\hline
Group & $n_c$ & $\varepsilon$ & $\rho$ & $w$ & peak (GiB) & set-up (s) & fast (ns) & direct ($\mu$s) & speed-up & $e_q/\varepsilon$\\
\hline
\multicolumn{11}{@{}l}{GOCE positions}\\
$g_r$ & 1 & $10^{-6}$ & 3 & 7 & 1.6 & 0.74 & 16 & 104 & 4586 & 0.79\\
 &  & $10^{-10}$ & 6 & 11 & 2.9 & 0.99 & 23 & 104 & 3228 & 0.17\\[3pt]
$\mathbf g_h$ & 2 & $10^{-6}$ & 5 & 7 & 4.2 & 1.69 & 21 & 166 & 4504 & 0.78\\
 &  & $10^{-10}$ & 8 & 11 & 5.4 & 2.02 & 31 & 166 & 3307 & 0.17\\[3pt]
$\Gamma_{rr}$ & 1 & $10^{-6}$ & 4 & 7 & 1.6 & 0.78 & 16 & 106 & 4608 & 0.79\\
 &  & $10^{-10}$ & 7 & 11 & 2.9 & 1.03 & 24 & 106 & 3168 & 0.17\\[3pt]
$(\Gamma_{r\theta},\Gamma_{r\phi})$ & 2 & $10^{-6}$ & 6 & 7 & 4.2 & 1.63 & 20 & 170 & 4710 & 0.70\\
 &  & $10^{-10}$ & 9 & 11 & \textbf{6.7} & 2.34 & 36 & 170 & 2898 & 0.16\\[3pt]
horizontal shear & 2 & $10^{-6}$ & 6 & 7 & 4.2 & 2.29 & 20 & 282 & 6733 & 0.62\\
 &  & $10^{-10}$ & 9 & 11 & \textbf{6.7} & 3.32 & 37 & 282 & 4119 & 0.15\\
\hline
\multicolumn{11}{@{}l}{Topographic shell, $10^8$ points}\\
$g_r$ & 1 & $10^{-6}$ & 8 & 7 & 2.9 & 1.08 & 20 & 103 & 3375 & 0.75\\
 &  & $10^{-10}$ & 12 & 11 & 4.1 & 1.40 & 29 & 103 & 2373 & 0.17\\[3pt]
$\mathbf g_h$ & 2 & $10^{-6}$ & 10 & 8 & \textbf{6.6} & 2.44 & 31 & 170 & 3083 & 0.12\\
 &  & $10^{-10}$ & 14 & 12 & \textbf{9.0} & 3.19 & 56 & 170 & 1942 & 0.19\\[3pt]
$\Gamma_{rr}$ & 1 & $10^{-6}$ & 10 & 8 & 4.1 & 1.48 & 23 & 103 & 2728 & 0.11\\
 &  & $10^{-10}$ & 13 & 12 & 5.3 & 1.58 & 37 & 103 & 1961 & 0.11\\[3pt]
$(\Gamma_{r\theta},\Gamma_{r\phi})$ & 2 & $10^{-6}$ & 10 & 8 & \textbf{6.6} & 2.51 & 31 & 171 & 3055 & 0.12\\
 &  & $10^{-10}$ & 13 & 12 & \textbf{9.0} & 3.03 & 54 & 171 & 2017 & 0.19\\[3pt]
horizontal shear & 2 & $10^{-6}$ & 10 & 8 & \textbf{6.6} & 3.44 & 30 & 285 & 4409 & 0.07\\
 &  & $10^{-10}$ & 13 & 12 & \textbf{9.1} & 4.46 & 55 & 285 & 2860 & 0.12\\
\hline
\end{tabular}
\end{table*}

\begin{table*}
\caption{Computing time against the number of threads, on the processors of Table~\ref{tab:perf}, for
$\mathbf B$ with $\nabla\mathbf B$ of LCS-1 on the Swarm shell ($10^7$ points for the fast method, $10^6$ for
the direct summation) and $\mathbf g$ of EGM2008 on the GOCE shell ($10^7$ and $10^5$ points), both at
$\varepsilon=10^{-10}$ ($\rho=9$ and 8, $w=11$): set-up time, evaluation time per point of the fast method and
of the direct summation, and the speed-up over one thread, with the parallel efficiency in brackets. Up to
12 threads each thread has a core of its own, the first 6 on the processor whose memory holds the grid; 24
threads use both hardware threads of every core. The points are drawn uniformly, so they read the
grid with less locality than the orbit positions of Table~\ref{tab:perf}, and a point of the fast method
takes longer than there.
The largest error is $0.35\,\varepsilon$ for LCS-1 and $0.17\,\varepsilon$ for EGM2008 at every number of
threads.}
\label{tab:threads}
\begin{tabular}{@{}lrrrrrrr@{}}
\hline
 & & & & & \multicolumn{3}{c}{speed-up (efficiency)}\\
Case & Threads & set-up (s) & fast (ns) & direct ($\mu$s) & set-up & fast & direct\\
\hline
LCS-1, $\mathbf B$, $\nabla\mathbf B$ & 1 & 0.53 & 1508 & 71.7 & 1.0 (100\%) & 1.0 (100\%) & 1.0 (100\%)\\
 & 2 & 0.33 & 873 & 36.0 & 1.6 (81\%) & 1.7 (86\%) & 2.0 (100\%)\\
 & 4 & 0.20 & 520 & 20.5 & 2.7 (68\%) & 2.9 (72\%) & 3.5 (87\%)\\
 & 6 & 0.15 & 363 & 14.7 & 3.6 (59\%) & 4.2 (69\%) & 4.9 (81\%)\\
 & 12 & 0.14 & 239 & 7.38 & 3.7 (31\%) & 6.3 (53\%) & 9.7 (81\%)\\
 & 24 & 0.16 & 272 & 6.83 & 3.3 (14\%) & 5.5 (23\%) & 10.5 (44\%)\\[3pt]
EGM2008, $\mathbf g$ & 1 & 44.5 & 1582 & 2683 & 1.0 (100\%) & 1.0 (100\%) & 1.0 (100\%)\\
 & 2 & 23.3 & 822 & 1360 & 1.9 (96\%) & 1.9 (96\%) & 2.0 (99\%)\\
 & 4 & 13.4 & 466 & 762 & 3.3 (83\%) & 3.4 (85\%) & 3.5 (88\%)\\
 & 6 & 10.1 & 354 & 556 & 4.4 (74\%) & 4.5 (75\%) & 4.8 (80\%)\\
 & 12 & 9.0 & 316 & 339 & 5.0 (41\%) & 5.0 (42\%) & 7.9 (66\%)\\
 & 24 & 14.6 & 324 & 259 & 3.1 (13\%) & 4.9 (20\%) & 10.3 (43\%)\\
\hline
\end{tabular}
\end{table*}

The set-up is repaid once the time saved per point exceeds it. For all eight cases in
Table~\ref{tab:perf} this happens between $1.5\times10^4$ and $3\times10^4$ points, almost independently of
the degree: from $L=185$ to 2190 the set-up and the time of the direct summation per point both grow by a
factor of about 100 to 210.

The time per point grows much more slowly with the accuracy than the arithmetic of the window sum
(Section~\ref{sec:evalcost}). From $\varepsilon=10^{-3}$ to $10^{-13}$ (Table~\ref{tab:accuracy}), the
number of multiply-adds $w^2\rho\,n_c$ grows by a factor of about 27 for $\mathbf B$, but the time per point
only by a factor of about 3. The cost of a point is therefore set mostly by work that does not depend on $w$
and $\rho$, and by the time to read the grid from memory, rather than by the arithmetic. The comparison of
the two models shows the memory cost directly: at $\varepsilon=10^{-6}$ a point of $\mathbf g$ from
EGM2008 needs about 70 percent of the multiply-adds of a point of $\mathbf B$ from LCS-1 but still takes
longer, 63 against 55~ns, because it reads a grid of 4.8~GiB instead of 54~MiB, which is far larger than the processor caches.

At high degree, reading memory can cost more than the arithmetic of the window sum. A window reads
$8w^2\rho\,n_c$ bytes, with $\rho\,n_c$ padded to a multiple of four, about 27~kB for the LCS-1 example, at a place that depends on the point, so scattered
points read scattered parts of a grid that, at high degree, is much larger than the processor caches. We
therefore process the points in chunks, sort each chunk by grid block with a counting sort, so that
consecutive points read nearby memory, and distribute blocks of sorted points over threads; each point's
outputs are written directly to its place in the caller's arrays. Each point is computed by the same operations in the same order
whatever the chunk size and number of threads, so the results are bitwise reproducible. The scratch space of the threads is allocated with the evaluation workspace, before the first call. The sort arrays are allocated by the first call and enlarged only when a later call has more points, up to the chunk size, so their size does not depend on the number of points and repeated calls of the same size allocate no memory. Points with
non-finite coordinates give non-finite outputs without affecting the others.

Table~\ref{tab:threads} gives the times against the number of threads for $\mathbf B$ with
$\nabla\mathbf B$ of LCS-1 on the Swarm shell and for $\mathbf g$ of EGM2008 on the GOCE shell, both at
$\varepsilon=10^{-10}$. The direct summation, which reads only the coefficients, scales well. The fast
method scales well up to 6 threads for both models. Beyond, it still gains for LCS-1, whose point on 12
threads takes 34 percent less time than on 6, but little for EGM2008, 11 percent. The grid lies in the memory of the first
processor, whose memory channels then limit the window sums of all threads, and the threads on the second
processor read it from there. The set-up of LCS-1 scales less well. The second hardware thread of each core gains nothing for
EGM2008, lengthens a point of LCS-1 by 14 percent, and lengthens the set-up of both. The clock of each core
was left to the firmware of the computer, which raises a busy core from 2.4~GHz up to 3.2~GHz. One thread ran
at 3.1 to 3.2~GHz, and the threads of the direct summation at the highest clock the firmware allows for
their number (2.6~GHz on 6 or more cores), but during the fast method it often held the cores near 2.4~GHz,
all but the first on up to 6 threads and all of them on 12, so that the speed-ups of the fast method over one
thread are understated; on 2 threads for LCS-1, for example, the second core ran near 2.4~GHz.

On a dense grid the method is faster still. We evaluated $\mathbf g$ of EGM2008 at all
$2.33\times10^8$ nodes of the 1 arc-minute ETOPO 2022 grid on Earth's topographic surface
(Section~\ref{sec:accuracy}), with the shell and the radial functions of Table~\ref{tab:surface}. At
$\varepsilon=10^{-6}$ the set-up takes 13~s and the evaluation 12~s (53~ns per node), and at $10^{-10}$, 16
and 31~s (132~ns per node). The direct summation, timed on $10^5$ of the nodes at 338~$\mu$s per node, would
take about 21.9~h, so that the method is 3200 and 1700 times faster, with errors of at most
$0.02\,\varepsilon$ and $0.04\,\varepsilon$ at those $10^5$ nodes.

Finally, we compare potsynth with the method of \citet{Ivanov2018}, the closest method for points
scattered in a shell (Section~\ref{sec:bg-3d}). Their software for EGM2008 is no longer available, but that of
\citet{IvanovPetrushev2020} for the geomagnetic field is \citep{emmsynth}, and we compared it with
potsynth on the model it was written for, the Enhanced Magnetic Model EMM2017 ($L=790$; \citealt{EMM2017}), at 2019.0. Their code
precomputes the three geocentric components of $\mathbf B$ on 45 confocal ellipsoids from 415~m below
the reference ellipsoid to 1000~km above it, each with a grid of $1482\times2960$ nodes, and evaluates
each component with needlets over 18 nodes in each direction and Lagrange interpolation across the 4
nearest ellipsoids, for a target error of 1~nT. On the Swarm shell, at $10^7$ uniformly drawn points and at points near
its ends and the poles, their code reaches $e_q$ of $7.2\times10^{-7}$ and
$7.3\times10^{-7}$ for the radial and horizontal components, at most 0.039~nT, against the direct
summation, and potsynth at $\varepsilon=10^{-6}$ reaches $7.7\times10^{-7}$ and $7.8\times10^{-7}$, at
most 0.042~nT. At this common accuracy, and on the computer and with the settings of
Table~\ref{tab:perf}, their code, which is serial, took 12.6~min on one core to precompute its grids, which,
with those of their secular variation, fill 9.6~GB of files, and 23~$\mu$s per point to evaluate them,
without the reading and writing of its text files and the 7~s it takes to load its grids, with a peak memory of 7.7~GB. The set-up of potsynth ($\rho=4$, $w=7$) took 2.4~s on one thread and
0.47~s on 12, for a grid of 0.50~GB, and its evaluation 446~ns per point on one thread and 76~ns on 12, with
a peak memory of 1.0~GB. On one thread, potsynth is therefore 320 times faster to set up and 51 times faster
per point.

\section{Conclusions}
\label{sec:conclusions}

We have described a method that evaluates an internal potential-field model and its first and second
derivatives at points scattered in a spherical shell, at a cost per point that does not depend on the
maximum degree $L$. Its main results are the following.
\begin{enumerate}
\item \emph{One radial basis for all outputs.} A weighted singular value decomposition replaces the
radial factors of all degrees by far fewer functions than degrees: on a 250--800~km shell, 10 to 14 for $\mathbf B$ of
LCS-1 and 8 to 13 for $\mathbf g$ of EGM2008, for tolerances from $10^{-6}$ to $10^{-10}$
(Section~\ref{sec:svd}, Fig.~\ref{fig:radialbasis}). For the same root-mean-square accuracy, a Taylor
series in height needs about 2.5 times as many terms on that shell, and 12 to 41 times as many on shells of
1000 to 3000~km at $L=2190$ (Section~\ref{sec:taylor}, Fig.~\ref{fig:radialterms}).
\item \emph{Error control for each irreducible component.} The weights are the per-degree mean squares of
the radial, horizontal and shear components (eq.~\ref{eq:Wq} and Section~\ref{sec:weights}), so that the error of each
component is controlled relative to its own size, however small it is next to the others
(Table~\ref{tab:weights}), and in any orientation of the coordinate system. The radial step and the window each receive half
of the tolerance, and a bound from the addition theorem controls the maximum error of the radial step,
not only its root mean square, down to a rounding floor of the bound that depends on the model and the
shell (eq.~\ref{eq:rankcheck}; Sections~\ref{sec:svd} and \ref{sec:window}).
\item \emph{An exact angular representation with a precomputed NUFFT.} Each angular function is
represented exactly as a Fourier series on the torus, with the sign $(-1)^s$ for vector and tensor
components (Section~\ref{sec:fourier}, Fig.~\ref{fig:doubled}). Its FFT is done once, at set-up, on a
pre-sharpened grid, so that a point costs one weighted sum over $w\times w$ nodes, with $w=7$ to 11 for
tolerances from $10^{-6}$ to $10^{-10}$ on satellite shells, shared by all outputs and radial functions and with no special
treatment at the poles (Section~\ref{sec:grid}, Figs~\ref{fig:windowft} and \ref{fig:window}).
\item \emph{Accuracy.} The maximum error of every irreducible component stays below the tolerance: for
LCS-1 at $10^7$ Swarm positions for tolerances from $10^{-3}$ to $10^{-13}$, following the tolerance over
ten orders of magnitude (Table~\ref{tab:accuracy}); at all $1.22\times10^9$ Swarm positions and all
$1.05\times10^8$ GOCE positions at $10^{-6}$ and $10^{-10}$ (Table~\ref{tab:perf}); and for EGM2008 on
Earth's topographic surface, where 96 percent of the points lie inside $r=a$, from $10^{-6}$ to $10^{-12}$
(Table~\ref{tab:surface} and Section~\ref{sec:accuracy}). In double-precision arithmetic the tolerance can therefore be set as low as $10^{-12}$ at all altitudes, and as
low as $10^{-13}$ on satellite shells.
\item \emph{Speed.} Including the set-up, the method is up to 74 times faster than
direct summation for LCS-1 and up to 3200 times faster for EGM2008, whose
$1.05\times10^8$ GOCE positions take 13 to 73~s instead of 9.7 to 32.9~h
(Table~\ref{tab:perf}), and 3200 times faster on a 1 arc-minute grid on Earth's surface. The gain grows with the degree, because direct summation costs $O(L^2)$ operations
per point and the window sum does not depend on $L$: for $N$ points the cost falls from $O(NL^2)$ to
$O(L^3+N)$, so the size of the model and the number of points add instead of multiplying.
At the same accuracy, potsynth is 320 times faster to set up
than the software of \citet{IvanovPetrushev2020} on EMM2017, and 51 times faster per point on one thread
(Section~\ref{sec:performance}).
\item \emph{Many outputs for little more.} Adding the gradient tensor to the field multiplies the time of
direct summation by 3.4 but that of the method by only 1.8 to 2.1, because all
outputs share one window sum and one set of radial functions; only for EGM2008 at $10^{-10}$, where the
grid of 22~GiB makes reading memory the limit, does it grow as much as that of direct summation
(Section~\ref{sec:performance}).
\item \emph{Set-up.} The set-up is repaid after $1.5\times10^4$ to $3\times10^4$ points, almost independently
of the degree (Section~\ref{sec:performance}).
\item \emph{Limits.} The set-up costs $O(L^3)$ operations, and
the grid requires $O(\sigma^2L^2\rho\,n_c)$ bytes of memory, 4.8 to 21.8~GiB for EGM2008
(eq.~\ref{eq:memory}, Table~\ref{tab:perf}); where memory is limited, the outputs can be requested in
smaller groups. On two processors, the evaluation of EGM2008 gains little beyond six threads, limited by
the memory of the processor that holds the grid (Table~\ref{tab:threads}).
Requested one irreducible component at a time, all of $\mathbf g$ and $\boldsymbol\Gamma$ at the
$1.05\times10^8$ GOCE positions can be evaluated on a computer with 8~GB, in 17~s at $10^{-6}$ and, in
smaller calls, 43~s at $10^{-10}$, against about 24~h for direct summation at its measured rate. On the shell of the topographic
surface the same holds at $10^{-6}$ in smaller calls, in 55~s, while at $10^{-10}$ three of the five components need about 9~GiB,
and so a computer with 16~GB (Table~\ref{tab:groups}).
\item \emph{Other fields.} The angular part of the method (the Fourier series on the torus, the
pre-sharpened grid and the window sum) applies unchanged to vector fields that are not gradients of a
potential, with radial functions given by the user in place of the radial separation
(Appendix~\ref{app:vshfield}).
\item \emph{Extensions.} Three extensions follow from the structure of the method; at present, potsynth
implements none of them. (a) A time-dependent model whose coefficients are expanded in temporal basis functions, such as
B-splines, can be evaluated as a model with one coefficient set for each basis function: all sets share one
grid and one window sum per point, and the outputs of the sets are combined with the temporal weights of
each point. At the low degrees of present core field models, however, direct summation is already fast.
(b) An external potential, whose radial factors are $(r/a)^{l}$ in place of $(a/r)^{l+1}$, needs step 1
redone with these powers and with the degree factors of an external field in place of those of Table~\ref{tab:channels}; steps
2 to 4 are unchanged, and an internal and an external part can share one radial decomposition and one grid.
Present external magnetic field models, such as those of magnetospheric current systems, are of low degree,
however, and direct summation is fast for them. (c) The adjoint, which maps values
at scattered points to coefficients, is needed by iterative least-squares solvers in order to fit a model
to scattered data without forming its design matrix. It consists of the transposes of the four steps in
reverse order: spreading each value onto the grid with the same window (a type-1 NUFFT), the FFT and
pre-sharpening, the transpose of the Legendre-to-Fourier conversion, and the transpose of the radial
combination, at a cost similar to that of the evaluation.
\item \emph{Software.} The method is implemented in the open-source library potsynth (Data availability).
\end{enumerate}

\begin{acknowledgments}
The European Space Agency (ESA) is gratefully acknowledged for providing Swarm and GOCE satellite data.
This research was enabled in part by support provided by the BC DRI Group and the Digital Research
Alliance of Canada (alliancecan.ca).
The authors used Claude (Anthropic, model Opus 5.5) to help develop the algorithm and its software, draft
text and prepare figures. The authors verified the algorithm, code and results, edited all text and
figures, and take full responsibility for the content of this paper.
\end{acknowledgments}

\begin{dataavailability}
The potsynth software that implements the method is available at
\url{https://github.com/palken1/potsynth}. Version 0.1.0 of potsynth, which computed the results of
this paper, is archived on Zenodo \citep{potsynthZenodo} at
\url{https://doi.org/10.5281/zenodo.25418894}, together with the data files and scripts which make
every figure and table, and the programs which computed the data. The LCS-1 model is available from DTU Space at
\url{https://www.spacecenter.dk/files/magnetic-models/LCS-1}, and EGM2008, of the National
Geospatial-Intelligence Agency (NGA), from the International Centre for Global Earth Models (ICGEM) at
\url{https://icgem.gfz.de}. The Swarm Level 1b magnetic data
are available from ESA at \url{https://swarm-diss.eo.esa.int}, and the GOCE Level 2 gravity gradients
(EGG\_TRF\_2) from the ESA GOCE Online Dissemination Service at \url{https://goce-ds.eo.esa.int}.
The ETOPO 2022 relief model \citep{ETOPO2022} is available from the NOAA National Centers for
Environmental Information at \url{https://doi.org/10.25921/fd45-gt74}.
The software of \citet{IvanovPetrushev2020} compared in Section~\ref{sec:performance}, with the
coefficients of EMM2017 that it reads, is available at \url{https://github.com/Ka-Iv/emmsynth_fast2}
\citep{emmsynth}.
\end{dataavailability}

\bibliographystyle{gji}

\appendix
\renewcommand\theequation{\Alph{section}\arabic{equation}}

\section{Notation}
\label{app:notation}

Table~\ref{tab:notation} lists the principal notation of the paper.

\begin{table*}
\caption{Principal notation.}
\label{tab:notation}
\begin{tabular}{@{}lp{0.33\textwidth}@{\qquad}lp{0.33\textwidth}@{}}
\hline
Symbol & Meaning & Symbol & Meaning\\
\hline
$a$ & reference radius & $c$ & functional (one output component), eq.~(\ref{eq:channel})\\
$r$, $\theta$, $\phi$ & radius, colatitude, longitude & $n_c$ & number of functionals requested\\
$r_{\min}$, $r_{\max}$ & radii of the shell & $s_c$ & number of horizontal indices of functional $c$\\
$u=a/r$ & inverse radius & $\alpha_l$, $p$ & degree factor and radial power\\
$[u_{\min},u_{\max}]$ & shell in terms of $u$ & $\Theta_c$, $D_c$ & colatitude and longitude operators of functional $c$\\
$l$, $m$ & degree, order & $\lambda_{s,l}$ & $(l+s)!/(l-s)!$, eq.~(\ref{eq:lambda})\\
$l_{\min}$, $L$, $M$ & smallest and largest degree, largest order & $\rho$ & number of radial functions\\
$K$ & constant of the potential ($a$ or $GM/a$) & $b_i$, $\beta_{p,l,i}$ & radial functions and coefficients, eq.~(\ref{eq:radapprox})\\
$C_l^m$, $S_l^m$ & fully normalized coefficients, eq.~(\ref{eq:V}) & $e_{p,l}$ & error of the radial factor $u^{l+p}$, eq.~(\ref{eq:qerr})\\
$\|C_l\|^2$ & squared amplitude of degree $l$, eq.~(\ref{eq:Cl}) & $u_j$, $\omega_j$ & radial nodes and quadrature weights, $j=0,\ldots,J$, eq.~(\ref{eq:quad})\\
$\bar P_l^m$, $\bar Y_l^m$ & normalized Legendre functions and harmonics, eq.~(\ref{eq:Ybar}) & $n_T$ & number of Chebyshev terms of the $b_i$, Section~\ref{sec:eval}\\
$\langle\cdot\rangle$ & average over the unit sphere & $\varsigma_i$, $\tau$ & singular values; tolerance of the radial bound, eq.~(\ref{eq:rank})\\
$\nabla_1$ & gradient on the unit sphere & $G_{c,i}$ & angular functions, eq.~(\ref{eq:Gci})\\
$\mathbf B$, $\nabla\mathbf B$ & magnetic field and its gradient & $\rho\,n_c$ & number of angular functions $G_{c,i}$\\
$V$, $\mathbf g$, $\boldsymbol\Gamma$ & potential, acceleration, gravity gradient tensor & $\hat G_{c,i}[k,m]$ & Fourier coefficients on the torus, eq.~(\ref{eq:fourier})\\
$\xi$ & angle of rotation of the horizontal axes & $\eta$, $w$ & window and its width in grid steps, eq.~(\ref{eq:es})\\
$q$, $s$ & irreducible component; multiple of $\xi$ through which it rotates & $n_f$, $h$, $\sigma$ & grid size, spacing and oversampling\\
$\gamma_c$ & factor in the magnitude of an irreducible component, eq.~(\ref{eq:fq}) & $\check G_{c,i}[\mu,\nu]$ & pre-sharpened grid values, eq.~(\ref{eq:Gcheck})\\
$W_{q,l}^2$ & per-degree mean square of $q$ on $r=a$, eq.~(\ref{eq:Wq}) & $\tilde G_{c,i}$ & window sums, eq.~(\ref{eq:windowsum})\\
$\hat W_{q,l}$ & normalized weight of $q$, eq.~(\ref{eq:What}) & $\zeta$ & shape parameter of the window, eq.~(\ref{eq:es})\\
$\bar W_{p,l}$ & weight of the radial factor $u^{l+p}$, eq.~(\ref{eq:Wbar}) & $\mathbf Y_l^m$, $\boldsymbol\Psi_l^m$, $\boldsymbol\Phi_l^m$ & vector spherical harmonics, eq.~(\ref{eq:vsh})\\
$\varepsilon$ & tolerance, eq.~(\ref{eq:requirement}) & $\mathbf U$ & vector field of Appendix~\ref{app:vshfield}, eq.~(\ref{eq:vshfield})\\
$e_q$ & measured relative error of $q$, eq.~(\ref{eq:measerr}) & $\mathcal R_{i,l}^m$, $\mathcal S_{i,l}^m$, $\mathcal T_{i,l}^m$ & its radial, poloidal and toroidal coefficients\\
$f_c$, $|f_q|$ & a functional; magnitude of $q$, eqs~(\ref{eq:channel}) and (\ref{eq:fq}) & $k$ & wavenumber in colatitude on the torus, eq.~(\ref{eq:fourier})\\
$\mathcal A_l^m$, $\mathcal B_l^m$ & colatitude operators of the shear, eq.~(\ref{eq:ops}) & $\mu$, $\nu$ & grid indices, $\theta_\mu=\mu h$, $\phi_\nu=\nu h$\\
$N$ & number of evaluation points & $\hat\eta$, $\kappa$ & transform of the window and its frequency, eq.~(\ref{eq:alias})\\
$z$ & $\ln(u_{\max}/u)$, Section~\ref{sec:compress} & $H_{c,i,m}$ & colatitude function of order $m$, eq.~(\ref{eq:Hm})\\
$X$, $Z$ & weighted samples, eq.~(\ref{eq:X}); right singular vectors & $N_\theta$ & number of colatitude nodes of the FFT, eq.~(\ref{eq:Hdft})\\
$J+1$ & number of radial nodes, Appendix~\ref{sec:discrete} & $\bar u$, $\Delta u$, $t$ & center and half width of the shell in $u$; $t$ in $[-1,1]$, eq.~(\ref{eq:umap})\\
$T_k$ & Chebyshev polynomial of degree $k$ & & \\
\hline
\end{tabular}
\end{table*}

\section{Mean squares of the irreducible components}
\label{app:norms}

This appendix gives the gains of eq.~(\ref{eq:Wq}) and derives them.

\subsection{The gains}
\label{app:gains}

For a degree-$l$ harmonic of unit mean square, an irreducible component with $s$ horizontal indices has mean square
\begin{gather}
  \lambda_{s,l}=\frac{(l+s)!}{(l-s)!}:\nonumber\\
  \lambda_{0,l}=1,\quad \lambda_{1,l}=l(l+1),\quad \lambda_{2,l}=(l-1)\,l\,(l+1)(l+2),
  \label{eq:lambda}
\end{gather}
so the gain in eq.~(\ref{eq:Wq}) is $\alpha_l^2\lambda_{s,l}$. Its square root
$|\alpha_l|\sqrt{\lambda_{s,l}}$ is the factor of the Meissl scheme \citep{RummelvanGelderen1995},
which relates the spectra of the potential and its derivatives: $l+1$ for $g_r$, $\sqrt{l(l+1)}$ for
$\mathbf g_h$, $(l+1)(l+2)$ for $\Gamma_{rr}$, $(l+2)\sqrt{l(l+1)}$ for $(\Gamma_{r\theta},\Gamma_{r\phi})$ and
$\sqrt{(l-1)l(l+1)(l+2)}$ for the horizontal shear, in units of $K/a$ and $K/a^2$. For the magnetic field
($K=a$) the radial and horizontal irreducible components add up to
\begin{equation}
  \bigl\langle|\mathbf B|^2\bigr\rangle(r)=\sum_l(l+1)(2l+1)\,u^{2l+4}\,\|C_l\|^2,
  \label{eq:LM}
\end{equation}
which, in the Schmidt coefficients of eq.~(\ref{eq:schmidt}), is the sum over degrees of the
Lowes--Mauersberger spectrum \citep{Mauersberger1956,Lowes1966,Lowes1974}, the geomagnetic counterpart of the degree variances of geodesy. The
rest of this appendix derives eq.~(\ref{eq:lambda}) and shows that the gain does not depend on the order
$m$.
Throughout, $Y=\bar Y_l^m$ and $Y'=\bar Y_{l'}^{m'}$ are real harmonics of either kind, cosine or sine,
of unit mean square, and $\nabla_1^2=\nabla_1\cdot\nabla_1$ is the Laplacian on the unit sphere (the
Laplace--Beltrami operator), with $\nabla_1^2Y=-l(l+1)\,Y$.

\subsection{Vector spherical harmonics}

Following \citet{Barrera1985}, define for each harmonic
\begin{equation}
  \mathbf Y_l^m=Y\,\hat{\mathbf r},\qquad
  \boldsymbol\Psi_l^m=\nabla_1Y,\qquad
  \boldsymbol\Phi_l^m=\hat{\mathbf r}\times\nabla_1Y .
  \label{eq:vsh}
\end{equation}
$\mathbf Y_l^m$ is radial, and $\boldsymbol\Psi_l^m$ and $\boldsymbol\Phi_l^m$ are tangent to the sphere
and perpendicular to each other; we call them poloidal and toroidal, and an internal field has no
toroidal part.
Their orthogonality relations, given by \citet[eq.~3.21]{Barrera1985} for complex orthonormal harmonics,
hold unchanged for the real $4\pi$-normalized harmonics used here, with $\langle\cdot\rangle$ in place of
$\int{\rm d}\Omega$:
\begin{gather}
  \bigl\langle\mathbf Y_l^m\cdot\mathbf Y_{l'}^{m'}\bigr\rangle=\delta_{ll'}\delta_{mm'},\nonumber\\
  \bigl\langle\boldsymbol\Psi_l^m\cdot\boldsymbol\Psi_{l'}^{m'}\bigr\rangle
  =\bigl\langle\boldsymbol\Phi_l^m\cdot\boldsymbol\Phi_{l'}^{m'}\bigr\rangle
  =l(l+1)\,\delta_{ll'}\delta_{mm'} ,
  \label{eq:vshorth}
\end{gather}
and all mixed products average to zero. This gives the cases $s=0$, $\lambda_{0,l}=1$, and $s=1$,
$\lambda_{1,l}=l(l+1)$, of eq.~(\ref{eq:lambda}): for one harmonic, a horizontal irreducible component is
$\nabla_1Y$ times its degree factor $\alpha_l$ (eq.~\ref{eq:channel}, Table~\ref{tab:channels}), $u^{l+p}$ and
the coefficient, and only $\nabla_1Y$ varies over the sphere.

\subsection{The horizontal shear}

For a smooth function $f$ on the unit sphere, let $\mathsf H=\nabla_1\nabla_1f$ be its covariant
Hessian, with components in the frame $(\hat{\boldsymbol\theta},\hat{\boldsymbol\phi})$
\begin{gather}
  H_{\theta\theta}=\partial_\theta^2f,\qquad
  H_{\phi\phi}=\frac{1}{\sin^2\theta}\,\partial_\phi^2f+\cot\theta\,\partial_\theta f,\nonumber\\
  H_{\theta\phi}=\frac{1}{\sin\theta}\bigl(\partial_\theta\partial_\phi f-\cot\theta\,\partial_\phi f\bigr).
  \label{eq:A-hess}
\end{gather}
Its trace is $\nabla_1^2f$, and its trace-free part $\mathsf H^{\rm tf}=\mathsf H-\frac12(\nabla_1^2f)\,\mathsf I$
satisfies
\begin{equation}
  2\,\|\mathsf H^{\rm tf}\|_F^2=(H_{\theta\theta}-H_{\phi\phi})^2+4H_{\theta\phi}^2 ,
  \label{eq:A-tf}
\end{equation}
where $\|\cdot\|_F$ is the Frobenius norm. For $f=\bar P_l^m(\cos\theta)\cos m\phi$,
$H_{\theta\theta}-H_{\phi\phi}=\mathcal A_l^m\cos m\phi$ and
$H_{\theta\phi}=\mathcal B_l^m\,\partial_\phi\cos m\phi$, with the operators of eq.~(\ref{eq:ops}), so
the right side of eq.~(\ref{eq:A-tf}) is the squared magnitude of eq.~(\ref{eq:fq}) for the horizontal
shear, with $\gamma_c=4$ for $\Gamma_{\theta\phi}$. In the gradient tensor, $\Gamma_{\theta\theta}$ and $\Gamma_{\phi\phi}$ also contain
the same term $r^{-1}\partial_rV$, which cancels in their difference, and $\Gamma_{\theta\phi}=H_{\theta\phi}/r^2$, so
the horizontal shear of $\boldsymbol\Gamma$ is that of $\mathsf H$ with $f=V$ at fixed $r$, divided by $r^2$.

On the unit sphere, whose Ricci curvature equals the metric, the Bochner identity \citep{Bochner1946} reads
\begin{equation}
  \tfrac12\,\nabla_1^2|\nabla_1f|^2=\|\mathsf H\|_F^2+\nabla_1f\cdot\nabla_1(\nabla_1^2f)+|\nabla_1f|^2 .
  \label{eq:A-bochner}
\end{equation}
The left side averages to zero over the closed sphere. For $f=Y$, with $\nabla_1^2Y=-l(l+1)\,Y$ and
eq.~(\ref{eq:vshorth}), the average of eq.~(\ref{eq:A-bochner}) gives
$\langle\|\mathsf H\|_F^2\rangle=l^2(l+1)^2-l(l+1)$. Removing the trace,
$\frac12\langle(\nabla_1^2Y)^2\rangle=\frac12l^2(l+1)^2$, leaves
\begin{equation}
  \begin{split}
  &\bigl\langle(H_{\theta\theta}-H_{\phi\phi})^2+4H_{\theta\phi}^2\bigr\rangle
  =2\,\bigl\langle\|\mathsf H^{\rm tf}\|_F^2\bigr\rangle\\
  &\qquad=l^2(l+1)^2-2\,l(l+1)=(l-1)\,l\,(l+1)(l+2),
  \end{split}
  \label{eq:A-lambda2}
\end{equation}
which is $\lambda_{2,l}$.

\subsection{Independence of the order}

The mean square of a single functional, $\Theta_c[\bar P_l^m]\,D_c[\cos m\phi]$, depends on $m$: for example,
those of ${\rm d}\bar P_l^m/{\rm d}\theta\,\cos m\phi$ and of $m\,\bar P_l^m/\sin\theta\,\sin m\phi$ differ.
Summed over the functionals of an irreducible component with the factors $\gamma_c$, however, they give
the pointwise magnitude of that component: $Y^2$ for a scalar one, $|\nabla_1Y|^2$ for the horizontal and
radial--horizontal ones, and eq.~(\ref{eq:A-tf}) for the horizontal shear. By
eqs~(\ref{eq:vshorth}) and (\ref{eq:A-lambda2}), its average is $\lambda_{s,l}$ whatever $m$, for cosine
and sine harmonics alike. The polarized forms of the same identities make different degrees and orders
orthogonal, and since all functionals of an irreducible component share $\alpha_l$, this gives
eq.~(\ref{eq:Wq}).

\section{Computing the radial basis}
\label{app:radial}

\subsection{Nodes and quadrature}
\label{sec:discrete}

To compute the radial functions we need the factors $u^{l+p}$ at a finite set of radii, and a way to
measure an error over the whole shell from those samples. We describe the shell by a coordinate $t$ that
runs from $-1$ at its top ($u=u_{\min}$) to 1 at its bottom ($u=u_{\max}$),
\begin{gather}
  u(t)=\bar u+\Delta u\,t,\nonumber\\
  \bar u=\tfrac12(u_{\min}+u_{\max}),\qquad \Delta u=\tfrac12(u_{\max}-u_{\min}),
  \label{eq:umap}
\end{gather}
and sample at the $J+1$ Chebyshev--Lobatto points $t_j=\cos(\pi j/J)$, $j=0,\ldots,J$, that is, at
$u_j=\bar u+\Delta u\,t_j$. These points cluster toward the ends of the interval, which is what makes
polynomial interpolation on them accurate \citep[chap.~2]{Trefethen2013}. The error of a radial factor,
$e_{p,l}(u)$ (Section~\ref{sec:weights}), is measured by its mean square over the shell with the Chebyshev
weight, which the samples give directly:
\begin{equation}
  \int_{-1}^{1}\frac{e_{p,l}(u(t))^2}{\sqrt{1-t^2}}\,{\rm d}t
  \approx\frac{\pi}{J}\sum_{j=0}^{J}\omega_j\,e_{p,l}(u_j)^2,
  \label{eq:quad}
\end{equation}
with $\omega_0=\omega_J=\frac12$ and $\omega_j=1$ otherwise. The weight $1/\sqrt{1-t^2}$ counts the inner
and outer boundaries of the shell somewhat more than its middle, and with it the sum is exact whenever
$e_{p,l}^2$ is a polynomial of degree below $2J$: in $\psi$, with $t=\cos\psi$, it is the trapezoidal rule, which
integrates $\cos k\psi$ exactly for $k<2J$.

Each factor $u^{l+p}$ is a polynomial of degree $l+p\le L+3$, so $L+4$ nodes ($J=L+3$) would represent
every factor exactly; far fewer are needed. The interpolation error of a factor on $J+1$ nodes is at most twice the
sum of the coefficients of its Chebyshev series, $\sum_k c_kT_k(t)$ with $T_k(\cos\psi)=\cos k\psi$, beyond
degree $J$ \citep[chap.~4]{Trefethen2013}. The Chebyshev coefficients of $(u/u_{\max})^{l+p}$ are positive and
follow from those of $(u/u_{\max})^{l+p-1}$ by a three-term recurrence, so this sum is computed without
cancellation. We take for $J$ the smallest degree at which the sum, added over the degrees with the factors
$\sqrt{2l+1}\,\hat W_{q,l}$ of eq.~(\ref{eq:rankcheck}), is below the unit roundoff $2^{-53}$ times the same
sum of the factors themselves, for every irreducible component; more nodes could not be told apart from
the rounding of a number in double precision. This interpolation error is the term $I$ of
Appendix~\ref{sec:rhoselect}. $J$ therefore depends on the model and the shell, but not on $\varepsilon$.
If $r_{\min}=r_{\max}$ to rounding,
the single function $b_1=1$ is used, with $\beta_{p,l,1}=\bar u^{\,l+p}$.

\subsection{Functions and coefficients}
\label{sec:basisfns}

The radial functions and coefficients follow from the right singular vectors of eq.~(\ref{eq:X}), the
columns of $Z$, which are indexed by the nodes:
\begin{equation}
  b_i(u_j)=\frac{Z_{ji}}{\sqrt{\omega_j}},\qquad
  \beta_{p,l,i}=\sum_{j=0}^{J}\omega_j\,b_i(u_j)\,u_j^{\,l+p}.
  \label{eq:extract}
\end{equation}
The columns of $Z$ are orthonormal, so the $b_i$ are orthonormal in the discrete inner product
$\sum_j\omega_jf(u_j)g(u_j)$, and $\beta_{p,l,i}$ is the projection of $u^{l+p}$ onto $b_i$. The sum
$\sum_i\beta_{p,l,i}\,b_i$ over the $\rho$ functions is therefore the closest approximation to $u^{l+p}$, in the
weighted mean square over the nodes, that these functions can give. The projection uses the samples
$u_j^{\,l+p}$ themselves, not the rows of $X$, so it never divides by $\bar W_{p,l}$ and holds for degrees whose
weight is zero or very small. Each $b_i$ is stored as the
Chebyshev series of its interpolant through the nodes, $b_i(u)=\sum_{k}d_{ik}T_k(t)$, obtained with a
discrete cosine transform.

For $\varepsilon$ near the rounding level, the singular vectors of directions with singular values down
to $10^{-15}\varsigma_1$ must be accurate. Computed in double precision, they are not: the directions of
the highest degrees are lost in rounding, and the bound stops falling (at about $5\times10^{-10}$ for EGM2008 in
the topographic shell). We therefore form the samples, and compute the SVD by Householder QR followed by a
one-sided Jacobi SVD of the triangular factor \citep{DemmelVeselic1992}, in double-double arithmetic
\citep{Dekker1971},
with about 32 significant digits, and round the functions and coefficients to double precision once.
Factors with the same exponent $l+p$ are multiples of one function and enter as one row, with the root
sum of squares of their weights $\bar W_{p,l}$, which leaves $X^{\rm T}X$ unchanged. The matrix therefore
has one row per exponent, at most $L+3$, and $J+1\ll L$ columns, so
even in double-double arithmetic this step costs a small fraction of the set-up.

\subsection{Number of functions}
\label{sec:rhoselect}

The number of nodes, $J+1$, is fixed by the model and the shell, not by the tolerance, and we bound the
left side of eq.~(\ref{eq:rankcheck}) for every $\rho$ at once. Relative to the right side without $\tau$,
it is bounded for each rank by the sum of three parts, each the largest over the irreducible components,
$a_\rho=T_\rho+I+R_\rho$. The truncation $T_\rho$ is the
error of keeping $\rho$ of the $J+1$ functions. Since all $J+1$ reproduce $u^{l+p}$ up to the
interpolation error, the truncation part of $e_{p,l}$ is $\sum_{i>\rho}\beta_{p,l,i}\,b_i$, and we compute
$T_\rho$ from this sum, at
$8J+9$ points of the shell. These points lie between the nodes too, where the residual peaks, mostly next
to the ends of the shell. The interpolation error $I$ is the same for all ranks
(Appendix~\ref{sec:discrete}), and $R_\rho$ bounds what the rounding of the stored functions and
coefficients to double precision can change, which is of the order of the rounding of their sums at a
point; it grows slowly with $\rho$.
The functions are computed in double-double arithmetic, and $T_\rho$ is a sum rather than a difference of
nearly equal numbers, so $T_\rho$ has no rounding floor of its own. Since the functions are added one at a
time, all ranks together cost about as much as one, $O(LJ^2)$ operations per irreducible component, which
is small next to the Legendre sums of step 2. We take the smallest $\rho$ with $a_\rho\le\tau$.

The bound cannot fall below $I+R_\rho$, its floor, so a function is added only while $T_\rho$ exceeds a
tenth of the floor. When the first $\rho$ at which this fails still has $a_\rho>\tau$, the tolerance is
below, or within 10 percent of, the floor. We then take that $\rho$, whose bound is within 10 percent of the floor, and potsynth
reports the bound and the smallest tolerance the set-up supports, twice the bound or the error of the
check after the set-up (Section~\ref{sec:window}) if that is larger, so that a tolerance below the floor
is visible. The bound adds the errors of all degrees in absolute value, so its floor lies well above
$10^{-16}$ and depends on the model and the shell.

The $b_i$ are then shortened to the same number $n_T$ of Chebyshev terms: dropping the coefficients of
degree $n_T$ and higher raises the bound by at most $R_\rho/2^{-52}$ times the largest relative sum of the
dropped coefficients of a function, and they are dropped while this fits in the margin between $a_\rho$
and $\tau$, or, at the floor, in a tenth of the floor. At a point, the $b_i$ then cost little: one
recurrence for the $T_k(t)$, $k<n_T$, and $\rho$ dot products of length $n_T$.

\section{Vector fields that are not gradients of a potential}
\label{app:vshfield}

Steps 2 to 4 of the method (Section~\ref{sec:overview}) do not use the fact that the field is the gradient
of a potential: they apply to any sum of functionals of the form of eq.~(\ref{eq:channel}) in which the
radius has been separated from the degree. This appendix describes the case of a general vector field
in a shell, given in the vector spherical harmonics of eq.~(\ref{eq:vsh}), as potsynth implements it.

\emph{The field.} We write the field as
\begin{multline}
  \mathbf U(r,\theta,\phi)=\sum_{i=1}^{\rho}b_i(u)\sum_{l=l_{\min}}^{L}\sum_{m}
  \bigl[\mathcal R_{i,l}^m\,\mathbf Y_l^m\\
  +\mathcal S_{i,l}^m\,\boldsymbol\Psi_l^m+\mathcal T_{i,l}^m\,\boldsymbol\Phi_l^m\bigr],
  \label{eq:vshfield}
\end{multline}
where the sum over $m$ runs over the cosine and sine harmonics of eq.~(\ref{eq:Ybar}), and the $\rho$
functions $b_i(u)$, $u=a/r$, are given by the user; they take the place of the radial functions of
eq.~(\ref{eq:separated}). They describe the radial dependence: for a field known at $\rho$
radial nodes, $b_i$ may be the Lagrange or B-spline basis function of node $i$, and $\mathcal R_{i,l}^m$,
$\mathcal S_{i,l}^m$, $\mathcal T_{i,l}^m$ the coefficients at that node, so that the radial dependence of each degree can
be arbitrary. The poloidal part ($\mathcal S$) and the toroidal part ($\mathcal T$) are tangent to the sphere; an internal
potential field has only the radial part and a poloidal part, whose coefficients are a degree-dependent
multiple of $\mathcal R_{i,l}^m$, and no toroidal part.

\emph{Functionals.} With eq.~(\ref{eq:grad}), $\boldsymbol\Psi_l^m=\nabla_1\bar Y_l^m$ and
$\boldsymbol\Phi_l^m=\hat{\mathbf r}\times\nabla_1\bar Y_l^m$ give the components
\begin{gather}
  U_r=\sum_i b_i\sum_{l,m}\mathcal R_{i,l}^m\,\bar Y_l^m,\nonumber\\
  U_\theta=\sum_i b_i\sum_{l,m}\Bigl(\mathcal S_{i,l}^m\,\frac{\partial\bar Y_l^m}{\partial\theta}
  -\mathcal T_{i,l}^m\,\frac{1}{\sin\theta}\frac{\partial\bar Y_l^m}{\partial\phi}\Bigr),\nonumber\\
  U_\phi=\sum_i b_i\sum_{l,m}\Bigl(\mathcal S_{i,l}^m\,\frac{1}{\sin\theta}\frac{\partial\bar Y_l^m}{\partial\phi}
  +\mathcal T_{i,l}^m\,\frac{\partial\bar Y_l^m}{\partial\theta}\Bigr),
  \label{eq:vshcomp}
\end{gather}
and, on the unit sphere, the surface divergence and the radial component of the surface curl of the
tangential part $\mathbf U_h=(U_\theta,U_\phi)$,
\begin{gather}
  \nabla_1\cdot\mathbf U_h=-\sum_i b_i\sum_{l,m}l(l+1)\,\mathcal S_{i,l}^m\,\bar Y_l^m,\nonumber\\
  \hat{\mathbf r}\cdot\nabla_1\times\mathbf U_h=-\sum_i b_i\sum_{l,m}l(l+1)\,\mathcal T_{i,l}^m\,\bar Y_l^m .
  \label{eq:vshdivcurl}
\end{gather}
Each term is of the form of eq.~(\ref{eq:channel}) with one set of coefficients, those of one radial
function and one kind of harmonic, with $b_i(u)$ in place of $u^{l+p}$, a degree factor $\alpha_l$ of 1 or
$-l(l+1)$, and three of the
five colatitude operators of eq.~(\ref{eq:ops}): $\bar P_l^m$, ${\rm d}\bar P_l^m/{\rm d}\theta$ and
$\bar P_l^m/\sin\theta$. The toroidal part uses the same operators as the poloidal part with the roles of
$\theta$ and $\phi$ exchanged, so no new operator is needed. The irreducible components
(Section~\ref{sec:vsh}) are $U_r$, the horizontal vector $\mathbf U_h$, the divergence
and the curl, with $s=0$, 1, 0 and 0, and by eq.~(\ref{eq:vshorth}) the mean square of $\mathbf U_h$ at
degree $l$ is $l(l+1)$ times that of its poloidal and toroidal coefficients together.

\emph{Steps of the method.} Since the $b_i$ already separate the radius from the degree, the separated
form of eq.~(\ref{eq:separated}) holds exactly, with one coefficient set per function,
and step 1 is not needed: there is no singular value decomposition and no radial error, and the accuracy
in radius is that of the user's functions, for example of the interpolation between the nodes. Steps 2 and
3 compute, for each coefficient set and each functional, the Fourier series on the torus and its share of
the grid, as in Sections~\ref{sec:fourier} and \ref{sec:grid}, and step 4 forms all components of all
fields from one window sum per point, followed by the sum over $i$ with the values $b_i(a/r)$ at the point.
The grid holds $\rho\,n_c$ functions (eq.~\ref{eq:memory}), and a point costs $w^2\rho'\,n_c$
multiply-adds, where $\rho'\le\rho$ is the number of the $b_i$ that are nonzero at its radius (a few for
a B-spline or local Lagrange basis): the window sum reads only the grid values of those functions. The window width is chosen from $\varepsilon$ and checked against direct
summation for each irreducible component, as in Section~\ref{sec:window}, so that the requirement of
Section~\ref{sec:requirement} holds for the angular part.

The angular part of this evaluation, fields of spin weight 0 and 1 at arbitrary points on a sphere from
their double Fourier series and a NUFFT, is that of \citet{Reinecke2023}. What the method adds is the radial
dependence through the user's functions, with all radial functions and fields sharing one precomputed grid
and one window sum per point.

\end{document}